\documentclass[11pt]{article}
\usepackage[letterpaper,margin=1in,top=.93in,bottom=1in]{geometry}
\usepackage{amsmath,amssymb,booktabs,array,tabularx,graphicx,xcolor}
\usepackage[colorlinks=true,linkcolor=black,citecolor=accent,urlcolor=accent]{hyperref}
\definecolor{accent}{RGB}{0,86,105}
\hypersetup{pdftitle={Measurement order and the minimum number of syndrome extraction rounds},pdfauthor={Qiwei Zhang, Weijian Liu}}
\newcommand{\treepanel}[2]{%
\begin{minipage}{.49\linewidth}\centering
\textbf{#1}\par\smallskip
\setlength{\unitlength}{1pt}
\begin{picture}(198,94)
\put(46,82){\makebox(0,0){Tree}}
\put(121,82){\makebox(0,0){Chain}}
\put(7,47){\makebox(0,0){$A$}}
\put(15,24){\line(0,1){46}}
\multiput(15,24)(0,23){3}{\line(1,0){18}}
\multiput(43,24)(0,23){3}{\makebox(0,0){$\cdots$}}
\multiput(53,24)(0,23){3}{\line(1,0){24}}
\multiput(77,24)(0,23){3}{\circle*{5}}
{\color{accent}#2}
\multiput(165,24)(0,23){3}{\circle{6}}
\multiput(168,24)(0,23){3}{\line(1,0){10}}
\multiput(187,24)(0,23){3}{\makebox(0,0){$Z$}}
\put(46,9){\makebox(0,0){$h$ edges}}
\put(121,9){\makebox(0,0){$h$ edges}}
\end{picture}
\end{minipage}}
\begin{document}
\begin{center}
{\LARGE\bfseries Measurement order and the minimum number\\[3pt] of syndrome extraction rounds\par}
\vspace{.8em}
{\large Qiwei Zhang$^{1}$ and Weijian Liu$^{2}$\par}
\smallskip
{\small $^{1}$ The University of Melbourne, Melbourne, Australia\\
$^{2}$ Georgia Institute of Technology, Atlanta, GA, United States of America\par}
\end{center}
\begin{abstract}
How many noisy syndrome extraction rounds does an encoded block need before reuse? On the three-dimensional intertwined toric code, measuring the original checks by Pauli type suffices in one round. Moving one boundary measurement can hide a single-qubit error indefinitely. Adding local pair checks restores the missing signs. With the check list and detector rank fixed, clustering $\ell$ early measurements along the boundary gives an optimal duration of $\Theta(\min\{1+\ell,\tau\})$ rounds for exception probability $e^{-\Omega(\tau)}$, where $\tau$ ranges from a constant times $\log n$ to the dressed distance of the $n$-qubit code. We compare histories with indistinguishable records and require the physical residual to vanish in strength with fresh noise at fixed incoming error rate. When the history constraints admit sparse equations, recovery is equivalent to a linear lower bound on the fresh cost of hiding a syndrome in terms of its minimum data weight up to a constant fraction of $\tau$. The converse holds for independent faults and the decoder tolerates local coherent faults. Local stabilizer measurements require $\Theta(\tau)$ rounds in two dimensions and $\Theta(\sqrt{\tau})$ on the four-dimensional toric code. For independent ideal passes with bounded signal rank per block, we characterize local stochastic recovery by counting signs that correlated flips cannot imitate. On a positive-rate, linear-distance family with tree readout, independent faults allow one round, whereas correlated flips can defeat every duration. The marginal order needed to guarantee $O(q)$ error in estimating a tree's root sign at flip rate $q$ is $\Theta(1+q\log n)$.
\end{abstract}
{\small\noindent\textbf{Keywords}\enspace quantum error correction, syndrome extraction, single-shot decoding, subsystem codes, measurement scheduling, fault tolerance\par}

\section{Introduction}

On the left boundary of the intertwined toric code \cite{r1}, a single-qubit $X$ check can reveal a $Z$ error on its edge. Suppose we measure that check between two determinations of the same $Z$ plaquette sign. The $X$ outcome is then a fair coin, and the entire record has the same distribution with or without the error, however many times we repeat the sequence.

Stahl asked whether the small checks defining the code suffice for single-shot correction \cite[Sec. V]{r1}. We show that they do when all $Z$ checks precede all $X$ checks. Although the two orders measure exactly the same checks, they differ in which syndrome signs can be recovered from the record.

This example raises a question for a general measurement schedule. \emph{How many noisy rounds must a decoder observe before it can discard the record and release the block with a Pauli frame?}

A memory decoder can combine many noisy syndromes with a final readout \cite{r2,r3}. For a block about to enter another operation, the relevant quantity is the physical error left after the frame update. Following the residual bound of Fawzi, Grospellier and Leverrier \cite{r4} for quantum expander codes \cite{r5}, we keep the incoming error rate fixed as the fresh circuit noise decreases. Except on an event of probability at most $e^{-\Omega(\tau)}$, we require a single representative of the residual error modulo gauge. Conditional on success, its support must cover any prescribed $j$ sites with probability at most $\rho^j$, where $\rho$ tends to zero with the fresh noise rate. We vary the reliability scale over $\kappa\log n\le\tau\le d$, where $n$ is the number of data qubits, $d$ the dressed distance and $\kappa>0$ a constant.

\medskip\noindent \textbf{The round criterion.} Let $\mu(s)$ be the smallest number of data qubits on which a Pauli can produce syndrome $s$. Consider direct measurements of a stabilizer generating list of bounded weight and site participation. Then $r$ complete rounds ($1\le r\le d$) suffice if and only if there are constants $0<c<1/2$ and $\eta>0$ such that, for all sufficiently large blocks,
\begin{equation*}
 r\,|s|\ \ge\ \eta\,\mu(s)
 \qquad\text{whenever}\qquad 1\le\mu(s)\le c\tau.
\tag{1.1}
\end{equation*}

Here $|s|$ counts the violated checks. A string with two defects can be hidden by flipping just two reports per round, however far apart its endpoints lie. In four dimensions a square membrane of area $a$ has a boundary of order $\sqrt a$, and the required number of rounds changes accordingly. Table 1 gives the resulting bounds.

\begin{table}[htbp]
\small
\renewcommand{\arraystretch}{1.14}
\begin{tabularx}{\linewidth}{@{}p{.30\linewidth}Xp{.235\linewidth}@{}}
\toprule
\raggedright\arraybackslash \textbf{Code and measured checks} & \raggedright\arraybackslash \textbf{Schedule} & \raggedright\arraybackslash \textbf{Rounds for physical recovery} \\
\midrule
\raggedright\arraybackslash Intertwined toric code, original checks & \raggedright\arraybackslash All $Z$ before all $X$ & \raggedright\arraybackslash $1$ \\
\raggedright\arraybackslash Same checks & \raggedright\arraybackslash One boundary $X$ moved early & \raggedright\arraybackslash No number suffices \\
\raggedright\arraybackslash Same code with adjacent pair checks & \raggedright\arraybackslash $\ell$ consecutive early edges, other early edges isolated & \raggedright\arraybackslash $\Theta(\min\{1+\ell,\tau\})$ \\
\raggedright\arraybackslash Two-dimensional local stabilizer codes & \raggedright\arraybackslash Direct local stabilizer measurements & \raggedright\arraybackslash $\Theta(\tau)$ \\
\raggedright\arraybackslash Four-dimensional toric code on faces & \raggedright\arraybackslash Bounded-diameter stabilizers & \raggedright\arraybackslash $\Theta(\sqrt{\tau})$ \\
\raggedright\arraybackslash Subsystem surface code & \raggedright\arraybackslash Three-qubit checks grouped by axis & \raggedright\arraybackslash $\Theta(\tau)$ \\
\raggedright\arraybackslash Quantum Tanner code with tree readout & \raggedright\arraybackslash Independent flips / correlated flips of Section 7.2 & \raggedright\arraybackslash $1$ / no finite duration \\
\bottomrule
\end{tabularx}\par\smallskip
\textbf{Table 1. Optimal extraction times for physical recovery.} Each pass in the table takes one bounded-depth round. The lattice bounds assume bounded site density, check diameter and participation, with open or periodic boundaries in two dimensions and periodic boundaries in four. The lattice and triangle lower bounds allow adaptive queries. The impossibility results concern repetitions of the indicated schedules.\end{table}

\medskip\noindent \textbf{Model assumptions.} Each check uses a fresh ancilla coupled directly to its support. Preparations, gates, idles and readouts may fail, while report storage and classical processing are reliable. We count quantum extraction rounds up to the Pauli frame update and exclude classical decoding time, which can be exponential for the exact optimizations considered here.

\subsection{From confinement to an ordered measurement record}

Bomb\'{\i}n's single-shot construction relates the suppression of residual errors to confinement \cite{r6}. In gauge color codes and the three-dimensional subsystem toric code, local relations between gauge outcomes help distinguish measurement faults from data errors \cite{r7,r8,r9}. For stabilizer checks, Campbell gave a soundness condition for adversarial noise and asked for necessary and sufficient conditions under stochastic noise \cite{r10}. At $r=1$, (1.1) is linear confinement for the measured list. Quintavalle \emph{et al.} proved that this condition, with suitable distance growth, suffices for a sustainable stochastic threshold \cite{r11}. For linearly confined quantum low-density parity-check (LDPC) codes of Calderbank--Shor--Steane (CSS) type \cite{r12,r13}, Midha, Gopalakrishnan and Abanin obtained expected linear decoding time \cite{r14}. Zhao, Han and Liu proved a sustainable logical threshold for linearly confined quantum LDPC codes under local circuit channels with ideal final recovery \cite{r15}.

For gauge measurements, the number of violated generators alone does not determine the duration. The schedule can change which gauge signs persist \cite{r16} and, in dynamical codes, which stabilizers can be inferred over time \cite{r17}. We therefore minimize the number of fresh data and report changes that hide a difference $s$ in the final syndrome over a window $\mathcal W$. Write $\mathsf D_{\mathcal W}(s)$ for this minimum. Since the incoming error rate stays fixed, we charge only for changes during extraction.

\subsection{Main results}

\begin{itemize}
\item \textbf{Recovery from a complete record (Theorems 1 and 3).} Independent circuit noise requires (1.1) with $r|s|$ replaced by $\mathsf D_{\mathcal W}(s)$. The bound suffices under local stochastic and local coherent faults if the invisible differences and their output syndrome constraint admit equations of bounded row and column weight. A sparse relaxation also suffices if it preserves the bound. For direct readout the criterion reduces to (1.1).
\item \textbf{Measurement order at fixed detector rank (Theorem 4).} Adjacent pair measurements on a boundary row restore every stabilizer sign. A string of $m\le\ell$ consecutive edges in the early cluster can then be hidden at cost exactly $\min\{m,2r\}$ in the effective history. This gives the $\Theta(\min\{1+\ell,\tau\})$ law in Table 1.
\item \textbf{Readout correlations (Theorems 2 and 5).} For independent ideal passes with bounded signal rank per block, we give an exact test for local stochastic recovery. For independent circuit faults the corresponding test is exact for a bounded number of passes. On a positive-rate, linear-distance code with tree readout, one pass works under independent faults, yet correlations within each tree can erase the root sign in every pass while matching all independent rate-$q$ marginals up to order proportional to $q\log n$.
\end{itemize}

\medskip\noindent \textbf{Proof strategy.} Two histories with identical reports receive the same correction when the decoder coins are fixed. If the final syndromes differ, the two residuals must together explain the difference, which limits how much the two history laws can overlap. For the converse we compare this limit with the overlap obtained by changing a few fault labels. For the upper bound we assign a lower decoding cost to incoming errors, so that a second comparison with the minimizing history bounds each small residual component in terms of fresh faults alone.

Sections 2 and 3 state and prove the recovery criterion. Sections 4 and 5 specialize it to noisy signs and repeated check lists. Sections 6 and 7 use it to study measurement order on the slab and correlations in tree readout, respectively. Section 8 discusses implementation and open questions. Appendix A treats coherent faults and reuse, Appendix B develops the sign estimators and a criterion based on short parities, and Appendix C proves the tree reconstruction bound.

\section{Measurement model and recovery criterion}

A fault at a single circuit location can change both a reported sign and the data seen by later measurements. We keep these two effects separate when describing the record. Table 2 summarizes the notation.

\begin{table}[htbp]
\small
\renewcommand{\arraystretch}{1.14}
\begin{tabularx}{\linewidth}{@{}lX@{}}
\toprule
\raggedright\arraybackslash \textbf{Symbol} & \raggedright\arraybackslash \textbf{Meaning} \\
\midrule
\raggedright\arraybackslash $n,d,\tau$ & \raggedright\arraybackslash Number of data qubits, dressed distance and reliability scale \\
\raggedright\arraybackslash $\mathcal G,\mathcal S,H$ & \raggedright\arraybackslash Gauge group, center and chosen list of center generators \\
\raggedright\arraybackslash $\sigma(P),\mu(s),R_s$ & \raggedright\arraybackslash Syndrome of $P$, minimum weight for syndrome $s$ and a fixed minimizer \\
\raggedright\arraybackslash $\mathcal W,r$ & \raggedright\arraybackslash Ordered measurement window and number of rounds or repeated passes \\
\raggedright\arraybackslash $h=(E,f),\ f=(F,M)$ & \raggedright\arraybackslash Incoming Pauli $E$, fresh data changes $F$ and report shifts $M$ \\
\raggedright\arraybackslash $y,\Delta(y),\partial h$ & \raggedright\arraybackslash Reports, Pauli frame and terminal data error before the frame \\
\raggedright\arraybackslash $p,q,\delta,\rho$ & \raggedright\arraybackslash Incoming and fresh noise rates, exception probability and residual strength \\
\raggedright\arraybackslash $\mathcal O_{\mathcal W},Lh$ & \raggedright\arraybackslash Direction of the ideal record space and displacement caused by $h$ \\
\bottomrule
\end{tabularx}\par\smallskip
\textbf{Table 2.} Notation for a measurement window and its physical output.\end{table}

\subsection{Code, schedule and extraction circuit}

We use binary arithmetic for outcomes and write Paulis additively modulo phase. The bit $[P,A]$ is one if $P$ and $A$ anticommute, and $|P|$ counts the sites on which $P$ acts nontrivially. For a subsystem code \cite{r18,r19} on $n$ qubits with gauge group $\mathcal G$, the center and dressed distance are
\begin{equation*}
 \mathcal S=\mathcal G\cap\mathcal G^\perp,\qquad
 d=\min_{P\in\mathcal S^\perp\setminus\mathcal G}|P|,
\end{equation*}
where orthogonality denotes commutation. We assume at least one logical qubit. In the Pauli encoding $V$ of the logical and gauge subsystems, elements of $\mathcal G$ act on the gauge factor alone. Stabilizer codes have $\mathcal G=\mathcal S$.

Fix a possibly redundant generating list $H$ of $\mathcal S$ with consistent signs. Its maximum weight $w_H$ and maximum number $v_H$ of checks per site are bounded independently of $n$. Write $\sigma(P)=([P,A])_{A\in H}$ and fix a lightest Pauli $R_s$ for each attainable syndrome $s$. Thus $\mu(s)=|R_s|$. We take $\kappa\log n\le\tau\le d$ and $1\le r\le d$ for the reliability scale and the number of rounds, respectively, except where a converse allows more rounds. Here $\kappa>0$ is fixed and logarithms are natural.

A prescribed window $\mathcal W$ consists of $r$ rounds, each with at most $b_{\max}$ batches of mutually commuting nonidentity Hermitian gauge Paulis. The weight of each check is at most $w$, and each site participates in at most $D$ checks per round. All three bounds are independent of $n$. Checks in different batches may be incompatible, and each occurrence has its own report.

To measure $A$, a fresh ancilla in $|+\rangle$ controls its single-qubit factors in sequence. An $X$ readout, adjusted for the known sign of $A$, implements the projector $\Pi_{A,x}=(I+(-1)^x A)/2$ for bit $x$. A controlled $Y$ uses phase gates on the target around a controlled $X$. Coloring the checks in a batch by support overlap and running one color at a time gives depth at most
\begin{equation*}
 b_{\max}[1+w(D-1)](3w+2)
\end{equation*}
per round, including preparation and readout. Idles on live wires at unused steps ensure that every data qubit has a location in every round. The circuit uses $O(n)$ locations per round and assumes ancilla access to the indicated supports. With these couplings, bounded-diameter checks on a bounded-density lattice give a geometrically local circuit. We assess the block at the end of extraction, before any delay for classical decoding.

\subsection{Faults and physical output}

An incoming Pauli $E$ acts before extraction. Propagate fresh Pauli faults to the end of the round in which they occur. Let $F_j$ be the resulting data Pauli and $M_j$ the induced shifts of that round's reports, including actual readout flips. For the resulting history $h=(E,f)$ with $f=(F,M)$ write
\begin{equation*}
 \partial h=E+\sum_j F_j,\qquad
 |f|=\sum_j(|F_j|+|M_j|).
\end{equation*}

Propagation through Clifford gates and the identity $\Pi_{A,x}P=P\Pi_{A,x+[P,A]}$ give these additive contributions. We count a nonidentity single-site Pauli or a flipped report as one change. Each fresh location can affect at most $b_0$ such variables and each variable has at most $b_0$ possible sources, by bounded depth in both directions. Section 2.4 accounts for the effect of $F_j$ on later reports.

The decoder chooses a frame $\Delta(y)$ from the reports $y$ and private coins. To quantify the physical error left on the block, we require an event $\mathsf{Good}$ of probability at least $1-\delta$ and one random representative $R$ satisfying
\begin{equation*}
\begin{aligned}
 R&\equiv \partial h+\Delta(y)\pmod{\mathcal G}\quad\text{on }\mathsf{Good},\\
 \Pr[S\subseteq\operatorname{supp}R\mid\mathsf{Good}]
 &\le\rho^{|S|}\qquad (S\subseteq[n]).
\end{aligned}
\tag{2.1}
\end{equation*}

The same event and representative must work for every $S$. Both may depend on the full history and auxiliary randomness. They serve only in the analysis, and the controller releases every block.

\medskip\noindent \textbf{Independent circuit noise.} Each input site independently has Pauli probabilities $(1-p,p/3,p/3,p/3)$ on $(I,X,Y,Z)$. After each preparation, gate and idle, independently apply the identity with probability $1-q$ and otherwise a uniformly chosen nonidentity Pauli on its one or two output wires. Each readout flips independently at rate $q$. All draws are independent of the ideal measurement randomness.

\medskip\noindent \textbf{Local stochastic circuit noise (LS).} We allow arbitrary correlations among the Pauli faults and readout flips, sampled independently of the ideal measurement randomness. For any prescribed input sites $I$ and fresh circuit locations $J$ require
\begin{equation*}
 \Pr[I\cup J\subseteq\mathrm{faults}]\le p^{|I|}q^{|J|}.
\tag{2.2}
\end{equation*}

\medskip\noindent \textbf{Recovery.} Fix a maximally mixed initial gauge and allow any logical input. A family admits recovery if there exist an incoming rate $p\in(0,1/2)$ and a function $g(q)\to0$ as $q\downarrow0$ with the following property. For each sufficiently small fixed $q>0$ there are $b(q)>0$ and $N(q)$ such that every $n\ge N(q)$ in the family admits a decoder satisfying (2.1) with $\delta\le e^{-b(q)\tau}$ and $\rho\le g(q)$. For LS recovery the same decoder and bounds must work for every allowed law at those rates. The constructions also work for arbitrary initial gauge states.

\medskip\noindent \textbf{Changing a history.} Even in the independent model the entries of $f$ can be correlated. To change $F_j$ on one site, translate the physical Pauli label on the data leg of its last gate or idle in round $j$. This Pauli commutes past every remaining operation in the round, leaving all its reports unchanged. Each entry of $M_j$ can be toggled directly at readout. Thus any fresh change of weight $m$ requires at most $m$ label translations. The affinity $\sum_x\sqrt{\pi(x)\pi(x+z)}$ of an independent fresh label law $\pi$ with any nonzero translate is bounded below by
\begin{equation*}
 \beta(q)=\min_{l\in\{2,4,16\}}
 \left\{2\sqrt{(1-q)q/(l-1)}+(l-2)q/(l-1)\right\}>0
\end{equation*}
for $0<q<1/2$, with alphabet sizes corresponding to a readout, a single wire and two wires.

\subsection{Coherent circuit faults}

Purify the circuit, including a location at entry for each data site, and keep the reports in protected registers. We use the local fault-path bound of \cite{r20}, which allows a shared environment as in non-Markovian threshold analyses \cite{r21,r22}. The map before the frame is an isometry $\sum_B U_B$. A path $U_B$ follows the ideal circuit outside $B$. At a location in $B$ the path may act only on that location's wires and a shared environment. For input and fresh location sets $I,J$, respectively, assume
\begin{equation*}
 \left\|\sum_{B\supseteq I\cup J}U_B\right\|
 \le p_{\rm a}^{|I|} q_{\rm a}^{|J|}.
\tag{2.3}
\end{equation*}

This operator norm bound holds on arbitrary entering states including the environment. For instance, if each actual isometry differs from ideal by at most the corresponding amplitude, expand in these differences and sum unrestricted locations back into isometries.

The gauge and environment may start in any joint state independent of the logical input. Include its purification, encoding and the controlled frame in the full isometry $U$ from the logical input. Coherent recovery requires one deterministic frame rule for all allowed faults and initial states. For each such choice there must be a comparison isometry $W$ satisfying
\begin{equation*}
\begin{aligned}
 \|U-W\|&\le e^{-b_1\tau},\qquad \sum_s\|\phi_s\|^2=1,\\
 W|\psi\rangle&=\sum_s(R_s V\otimes I)(|\psi\rangle\otimes|\phi_s\rangle),\\
 \sum_{s:\,S\subseteq\operatorname{supp}R_s}\|\phi_s\|^2
 &\le (C q_{\rm a}^{\gamma})^{|S|}\qquad (S\subseteq[n]).
\end{aligned}
\tag{2.4}
\end{equation*}

The vectors $|\phi_s\rangle$ contain the gauge and all other retained wires and are independent of the logical input. Distinct syndromes occupy orthogonal data sectors, so the last line bounds the weight of sectors whose residual covers $S$. All bounds also hold with a reference. Positive $b_1,C,\gamma$ and the thresholds are uniform over all sufficiently large $n$, all sufficiently small amplitudes including zero, and all allowed faults and initial states.

\subsection{What the reports reveal}

A Clifford circuit imposes linear relations on its measurement outcomes. These relations underlie circuit constructions of sparse codes \cite{r23} and the outcome and spacetime codes of Delfosse and Paetznick \cite{r24}. In stabilizer simulation one can track them by propagating a tableau or a Pauli frame \cite{r25,r26}. Here we also need the central Pauli read by each deterministic parity, since that identifies the incoming errors that change it.

Index an occurrence by $(j,k)$, where $j$ is the round and $A_{j,k}$ is the check at position $k$ within it. Its report displacement is
\begin{equation*}
 (Lh)_{j,k}=\Big[E+\sum_{i<j}F_i,A_{j,k}\Big]+M_{j,k}.
\end{equation*}

\medskip\noindent \textbf{Lemma 1 (Ordered record).} The ideal report support for the maximally mixed code state is an affine space $y_*+\mathcal O$, where $\mathcal O=\mathcal O_{\mathcal W}$. For any logical state with maximally mixed gauge, the report law conditional on the Pauli faults is uniform on $y_*+\mathcal O+Lh$. Every other gauge state gives support contained there. Each $u\in\mathcal O^\perp$ reads a center element $A_u$ with $u\cdot L(E,0)=[E,A_u]$.

\medskip\noindent \emph{Proof.} Compute the ideal Fourier coefficient $\mathbb E(-1)^{u\cdot y}$ by starting at $P=I$ and traversing the measurements in reverse order. At a measurement of $A$ with parity bit $u_{j,k}$ for that occurrence, the update is
\begin{equation*}
 \sum_x(-1)^{u_{j,k} x}\Pi_{A,x}P\Pi_{A,x}
 =\begin{cases}A^{u_{j,k}}P & \text{if }[P,A]=0,\\ 0 & \text{if }[P,A]=1.\end{cases}
\end{equation*}

Every surviving product is a Hermitian gauge Pauli. Its expectation on mixed gauge vanishes unless the product is central, in which case it is a sign independent of the logical state. Thus the nonzero coefficients correspond exactly to deterministic parities. They form a subspace $\mathcal O^\perp$ with signs given by any realized string $y_*$. Fourier inversion gives the uniform coset law. An outcome of zero probability on the maximally mixed code state has a branch operator vanishing on the entire code, proving support containment. Commuting Paulis through the projectors shifts the record by $Lh$, and the product $A_u$ of the selected checks gives the stated commutation bit. $\square$

\subsection{The cost of hiding a syndrome}

By Lemma 1, two histories give identical report laws on maximally mixed gauge precisely when their difference $h=(E,f)$ satisfies $Lh\in\mathcal O_{\mathcal W}$. Introduce a formal output Pauli $R$ with the terminal syndrome of this difference and define
\begin{equation*}
\begin{aligned}
 \mathcal K_{\mathcal W}
 &=\{(h,R):Lh\in\mathcal O_{\mathcal W},\ \sigma(\partial h)=\sigma(R)\},\\
 \mathsf D_{\mathcal W}(s)
 &=\min\{|f|:(h,R)\in\mathcal K_{\mathcal W},\ \sigma(R)=s\}.
\end{aligned}
\tag{2.5}
\end{equation*}

The incoming change is free in this minimum. If $D_{\rm circ}$ instead counts changed fresh circuit locations, bounded propagation and the construction in Section 2.2 give $\mathsf D_{\mathcal W}/b_0\le D_{\rm circ}\le\mathsf D_{\mathcal W}$. Adding $R_s$ at the last data contacts of the final round gives $\mathsf D_{\mathcal W}(s)\le\mu(s)$. By Lemma 1 every input-only change with zero syndrome is invisible, since it commutes with every $A_u$. Thus a minimizing history of fresh weight $m$ can take $E=R_s+\sum_j F_j$, of weight at most $\mu(s)+m$.

Call a linear space $\mathcal L$ a sparse relaxation when
\begin{equation*}
 \mathcal K_{\mathcal W}\subseteq\mathcal L
 \subseteq \{(h,R):\sigma(\partial h)=\sigma(R)\}
\end{equation*}
and it has homogeneous binary equations with bounded numbers of variables per row and rows per variable. A variable is one site in a Pauli layer, including the formal output layer, or one report bit. Replacing $\mathcal K_{\mathcal W}$ by $\mathcal L$ in (2.5) defines $\mathsf D_{\mathcal L}$.

For a nonnegative function $J$ on attainable syndromes write $\mathsf{Lin}(J)$ if, for some constants $0<c<1/2$ and $\eta>0$ independent of the family member,
\begin{equation*}
 J(s)\ge\eta\mu(s)\qquad(1\le\mu(s)\le c\tau)
\end{equation*}
for all sufficiently large $n$. The function may include the number of rounds.

\medskip\noindent \textbf{Theorem 1 (Recovery over a window).} For any family of prescribed windows, independent recovery requires $\mathsf{Lin}(\mathsf D_{\mathcal W})$. If some sparse relaxation has $\mathsf{Lin}(\mathsf D_{\mathcal L})$, a deterministic decoder achieves both joint LS and coherent recovery. The construction gives $\delta\le e^{-b\tau}$ and $\rho\le Cq^\gamma$ in (2.1) for sufficiently small $p,q$, and the analogous amplitude bound (2.4). In particular, when $\mathcal K_{\mathcal W}$ is sparse the three recovery conditions are equivalent to $\mathsf{Lin}(\mathsf D_{\mathcal W})$.

\medskip\noindent \textbf{Reuse over consecutive windows.} Suppose $J$ successive windows on the same code satisfy the sufficient condition of Theorem 1 with uniform parameters. With entry faults counted once and (2.3) holding in each window, the comparison isometry retains residual strength $Cq_{\rm a}^{\gamma}$ after every window, even when the environment persists throughout. Appendix A.3 bounds both the operator norm error after $J$ windows and the logical half-diamond distance $\tfrac12\|\mathcal E-\mathrm{id}\|_\diamond$ following ideal final recovery by $J e^{-b_2\tau}$, with $b_2>0$ independent of $J$.

\section{Proof of the recovery criterion}

The proof uses two comparisons. To obtain the lower bound, we pair histories that lead to identical reports and bound the overlap of their laws. To construct a decoder, we compare the selected history with two feasible alternatives on each connected component of the error.

\subsection{The overlap of two histories}

Let $x$ denote a full realization, including the reports, decoder coins and any auxiliary seeds in (2.1), and let $\pi$ be its density. Consider an involution $\iota$ preserving the underlying counting or product reference measure, the reports and the decoder coins. Suppose the final data errors $\partial h$ on paired histories differ in syndrome by a fixed $s\ne0$, and put $a=\mu(s)$.

\medskip\noindent \textbf{Lemma 2 (Paired histories).} There is a constant $K_H$ depending only on $w_H,v_H$ such that (2.1) implies, whenever $K_H\sqrt\rho\le1$,
\begin{equation*}
 \sum_x\sqrt{\pi(x)\pi(\iota x)}\le 2\sqrt\delta+(K_H\sqrt\rho)^a.
\tag{3.1}
\end{equation*}

\medskip\noindent \emph{Proof.} Use integrals for continuous seeds. The overlap measure on the left assigns at most $\sqrt{\pi(B)\pi(C)}$ to $B\cap\iota^{-1}C$ by Cauchy--Schwarz. Pairs with either history outside $\mathsf{Good}$ therefore contribute at most $2\sqrt\delta$. On double success the sum of the two representatives has syndrome $s$ since the frames agree.

Join sites sharing a check of $H$. Distinct components of the support of this sum meet disjoint check sets. Keep the components carrying nonzero syndrome. Their union still explains $s$ and thus has size $j\ge a$. Each component contains a site on a violated check, among at most $w_H|s|\le w_Hv_H a$ candidate roots. In a graph of degree bounded by $d_0\ge1$, at most $d_0^{2(i-1)}$ connected sets of size $i$ contain a specified root, by walking a spanning tree. Ordering components by their least eligible roots, choosing roots and composing $j$ into sizes gives at most $K_0^j$ unions for $K_0=2^{1+w_Hv_H}d_0^2$.

Assign each site of the union to a representative covering it. By (2.1) and the overlap bound each assignment costs at most $\rho^{j/2}$. With $K_H=4K_0$ and $K_H\sqrt\rho\le1$, summing over assignments and sizes costs at most $\sum_{j\ge a}(2K_0\sqrt\rho)^j\le(K_H\sqrt\rho)^a$, proving (3.1). $\square$

For the next comparison, keep the independent law for all faults except the readout flips, whose joint law may be arbitrary but independent of the other faults. Let $\nu$ be the law of the flip vector plus an independent uniform point of $\mathcal O_{\mathcal W}$. Conditional on the incoming error $E$ and all fresh faults other than readout flips, the report law is a translate of $\nu$ by Lemma 1. Use these conditioning variables, the reports and the decoder coins as coordinates, sampling all remaining variables conditionally from an auxiliary uniform seed. Translate $E$ by $R_s$ and keep the other coordinates and seed fixed. This changes the conditional report law by $T_z$, where $z=L(R_s,0)$ and $(T_z\nu)(y)=\nu(y+z)$.

Write $\mathcal A(P,Q)=\sum_y\sqrt{P(y)Q(y)}$ for affinity and define $W(s)=-\log\mathcal A(\nu,T_z\nu)$. The affinities under nonzero translations of a single-site Pauli and a binary flip at rate $x$ are $a_x=2\sqrt{(1-x)x/3}+2x/3$ and $z_x=2\sqrt{x(1-x)}$, respectively. The input and conditional report factors in (3.1) give
\begin{equation*}
 a_p^a\mathcal A(\nu,T_z\nu)=a_p^a e^{-W(s)}
 \le 2\sqrt\delta+(K_H\sqrt\rho)^a.
\tag{3.2}
\end{equation*}

For a successful family fix a small $q$ with $B=K_H\sqrt{g(q)}<a_p$ and choose $\eta>0$ with $A=a_p e^{-\eta}>B$. If $W(s)\le\eta a$, then $(1-B/A)A^a\le 2e^{-b(q)\tau/2}$. This is impossible for large $n$ and $1\le a\le c\tau$ when $c<\min\{1/2,b(q)/(2\log(1/A))\}$. Hence $\mathsf{Lin}(W)$ is necessary at this fixed rate.

\subsection{Necessity under independent circuit noise}

The preceding comparison integrated over readout noise. To bound the cost (2.5) directly, set $a=\mu(s)$ and $m=\mathsf D_{\mathcal W}(s)$ and translate the input and physical fault labels by a minimizing difference as in Section 2.5. Keep the reports and decoder coins fixed, sampling the unobserved outcomes conditionally as in Section 3.1. Given all fault labels, the conditional report law is unchanged because $Lh\in\mathcal O_{\mathcal W}$. At most $a+m$ input sites and $m$ fresh locations change, so the independent label affinities and Lemma 2 give
\begin{equation*}
 a_p^a(a_p\beta(q))^m\le 2\sqrt\delta+(K_H\sqrt\rho)^a.
\tag{3.3}
\end{equation*}

At the fixed $q$ used after (3.2), choose $\eta>0$ so that $a_p(a_p\beta(q))^\eta>K_H\sqrt{g(q)}$. Applying the comparison from Section 3.1 to (3.3) excludes $m\le\eta a$ for $1\le a\le c\tau$ with $c$ sufficiently small. Appendix A.2 shows that coherent recovery implies independent recovery, and the independent law is one of the joint LS laws.

\subsection{A decoder whose residual is controlled by fresh faults}

The decoder assigns a smaller cost to incoming errors than to fresh faults. For reports $y$ let $h_y$ have only readout flips, equal to $y+y_*$. Let $\operatorname{pr}_h$ drop the formal output layer. Choose the lexicographically first minimizer
\begin{equation*}
\widehat h=\underset{\tilde h+h_y\in\operatorname{pr}_h\mathcal L}{\arg\min}
   \big(\lambda|\widetilde E|+|\widetilde f|\big),\qquad \Delta(y)=\partial\widehat h,
\tag{3.4}
\end{equation*}
with a rational $0<\lambda\le\eta/[4(1+\eta)]$, taking $\eta\le1$. Both $h_y$ and every true history yielding $y$ are feasible by Lemma 1.

Set $R=R_{\sigma(\partial h+\Delta(y))}$. Feasibility of $h$ and $\widehat h$ puts their sum in $\operatorname{pr}_h\mathcal L$. Every lift has the indicated output syndrome, and any two such output Paulis differ by a zero-syndrome change in $\mathcal K_{\mathcal W}$. Thus $(h+\widehat h,R)\in\mathcal L$.

To compare the true and estimated histories we use a connected-component argument, as in stochastic threshold bounds for sparse codes \cite{r27,r28}. Here the graph has one vertex per physical source, per estimated variable and per output site of $R$. For each scalar equation of $\mathcal L$ applied to $(h+\widehat h,R)$, join in a clique the estimate and output vertices in the equation and all possible sources of its actual variables. Each input source affects one site and the fresh sources have incidence bounded by $b_0$ in both directions. Hence the graph has bounded degree and $O(nr)$ vertices. When a joint LS bound is already available on effective variables, as in Section 4, we can take each variable as its own source.

Activate all faulty sources, even if their contributions cancel, and all nonzero estimate and output vertices. Large components are unlikely because they contain many faulty sources. For small components we can bound the output weight by counting fresh faults alone.

\medskip\noindent \textbf{Lemma 3 (Size and fresh faults).} Let $t=\lfloor c\tau\rfloor$ in the linear bound. For constants $\xi,\alpha>0$, every active component $C$ with $u$ input and $v$ fresh faulty sources satisfies $u+v\ge\xi|C|$. If $|C|\le t/(b_0+2)$, its framed contribution agrees modulo $\mathcal{G}$ with its part of $R$ and
\begin{equation*}
v\ge\alpha\,|\operatorname{supp} R\cap C|.
\tag{3.5}
\end{equation*}

Here output sites are identified with their copies in the graph.

\medskip\noindent \emph{Proof.} Restrict to the sources, estimates and output sites of $C$, recomputing the actual variables from those sources. Each equation meets at most one active component, so the restriction still belongs to $\mathcal L$. All variables in this proof refer to that restriction. A lighter explanation of the restricted output syndrome could be substituted in the global representative, reducing its weight by the triangle inequality. Hence $w=|R|=\mu(\sigma(R))$. Put $a=|\widehat E|$ and $B=|\widehat f|$. We have $|E|\le u$ and $|f|\le b_0v$.

Adding the restricted difference to the global estimates preserves feasibility. It removes the component's estimates and adds its actual variables. Any overlap with estimates outside the component can only improve the cost bound. Optimality and the terminal syndrome relation imply
\begin{equation*}
\lambda a+B\le\lambda u+b_0v,\qquad
 w\le u+a+B+b_0v.
\end{equation*}

Since $|C|=u+v+a+B+w$, these inequalities give the first assertion. In a small component $\partial(h+\widehat h)+R$ has zero syndrome and weight at most $(b_0+2)|C|\le t<d$, hence is gauge.

To bound $w$ by fresh faults alone, put $f'=f+\widehat f$. From linear confinement of $\mathsf D_{\mathcal L}$, including the trivial case $w=0$,
\begin{equation*}
 \eta w\le |f'|\le B+b_0v.
\end{equation*}

Make a second feasible change to the global estimate. Keep the fresh difference $f'$ but change the input estimate by $P=R+\sum_j F'_j$, where $F'_j$ are the data parts of $f'$. This has exactly the syndrome of $E+\widehat E$ by the terminal condition. The replacement is allowed since an input-only change with zero syndrome is in $\mathcal{K}_{\mathcal{W}}$. This change removes the component's estimated fresh variables and adds actual ones of weight at most $b_0v$. The input cost increases by at most $\lambda |P|$, so optimality gives $B\le b_0v+\lambda|P|$. Using $|P|\le w+|f'|$ and $\lambda(1+1/\eta)\le1/4$, we obtain
\begin{equation*}
 B+b_0v\le 2b_0v+\lambda(w+|f'|)
 \le 2b_0v+\tfrac14(B+b_0v).
\end{equation*}

Combining the last two displays yields (3.5) with $\alpha=3\eta/(8b_0)$. $\square$

\medskip\noindent \emph{Completion of Theorem 1.} Take $\mathsf{Good}$ to be the event that every active component is small. Summing the gauge equivalences of Lemma 3 then gives the congruence in (2.1). At joint LS strengths $p,x$ a specified component of size $j$ requires all its $u$ input and $v$ fresh sources to be faulty. Its probability is at most $p^u x^v\le z^{\xi j}$, with $z=\max(p,x)$. In the physical model $x=q$. The rooted walk count of Lemma 2 gives
\begin{equation*}
 \Pr[\mathsf{Good}^{\,c}]\le C_0 nr\sum_{j>\lfloor c\tau\rfloor/(b_0+2)} (C_1 z^\xi)^j
 \le e^{-b\tau}
\end{equation*}
for small fixed thresholds, using $r\le d\le n$ and $\tau\ge\kappa\log n$. To cover a prescribed nonempty set $S$ on success, consider all components meeting its output vertices. For total size $j$, choosing their least roots in $S$, composing $j$ into sizes and walking the rooted trees costs at most $2^{|S|}C_2^j$ choices. Applying (2.2) to the union of the required sources and using both bounds of Lemma 3 gives joint probability at most $z^{\xi j/2}x^{\alpha|S|/2}$ for each choice. Summing over $j\ge|S|$ and dividing by $\Pr[\mathsf{Good}]\ge1/2$ gives strength $Cx^{\alpha/2}$. Appendix A.1 uses the same component bounds for coherent paths. $\square$

\section{Repeating a pass with noisy check signs}

Several parities of a record may measure the same stabilizer. When these parities overlap, a single faulty report can corrupt many of them at once. We therefore estimate each sign from the full block of reports that carries it. The independent-noise test asks how well two possible signs can be distinguished. The local stochastic test asks whether correlated flips can reproduce the effect of reversing a sign.

\subsection{Which checks count?}

In this section $r$ counts repetitions of a \emph{pass}, a fixed sequence of boundedly many rounds, with at most $d$ rounds in total. Let $L_0$ and $\mathcal O$ be the displacement map and ideal record direction for one pass. Partition the report coordinates into blocks $B_b$ such that $\mathcal O=\bigoplus_b\mathcal O_b$, with $\mathcal O_b$ supported on $B_b$. Define
\begin{equation*}
 V_b=\mathbb F_2^{B_b}/\mathcal O_b,\qquad
 H_b(E)=[L_0(E,0)_b],\qquad G_b=\operatorname{im}H_b,\qquad
 z_b(s)=H_b(R_s).
\end{equation*}

Brackets around one vector denote its quotient class. The \emph{signal rank} $\dim G_b$ counts the independent bits that an incoming Pauli can change in the ideal block after removing the random gauge outcomes. We assume $\dim G_b\le K$ for a constant $K\ge1$. Block lengths, $\dim V_b$ and the number of overlapping parities may grow.

The finest such partition can be found from $\mathcal O^\perp$. Join the coordinates of each inclusion-minimal nonempty parity support and take connected components, including isolated coordinates. Successively removing minimal supports decomposes every parity into a disjoint sum of minimal ones. This proves the direct sum property. Conversely, a minimal support crossing two blocks of a product decomposition would restrict to smaller deterministic parities. Refining the partition can only decrease the signal rank of each block, since the new signal is a projection of the old one.

A character $\chi:G_b\to\{1,-1\}$ is a multiplicative sign on this additive group. It extends to $V_b$ and thus defines a deterministic parity on $B_b$. By Lemma 1 there is a central Pauli $A_{b\chi}$ with
\begin{equation*}
 \chi(H_b(E))=(-1)^{[E,A_{b\chi}]}.
\end{equation*}

All extensions give the same Pauli modulo phase because they agree on the commutation bits for every $E$. Since $H$ generates the center and characters separate points, $H_b(E)=z_b(\sigma(E))$.

For the converses we require
\begin{equation*}
 \dim\mathcal O_{\mathcal W}=r\dim\mathcal O.
\tag{4.1}
\end{equation*}

By Lemma 1 every ideal pass has support in the same affine space even as the gauge state changes. Hence $\mathcal O_{\mathcal W}\subseteq\mathcal O^{\oplus r}$, and equality of dimensions means that the ideal record on the mixed code state has the product law of $r$ separate passes. Both dimensions follow from the linear commutation tests in Lemma 1. Direct stabilizer readout and the trees in Section 7 satisfy (4.1). Repeatedly measuring a persistent random gauge sign can violate it.

For a block carrying a single sign, write $G_b=\{0,g\}$. Under independent noise the relevant statistic is the total variation distance between the noisy law and its translate by $g$. Under LS noise we ask whether an allowed random flip set has quotient class $g$ with probability one. Characters let us apply both tests to blocks carrying several signs.

\medskip\noindent \textbf{Independent flips.} Let $\nu_{b,x}$ be the law on $V_b$ induced by independent report flips of rate $x$, and write $(T_z\nu)(v)=\nu(v+z)$. Fix $0<x_0<1/2$ and $0<\epsilon<1$. Retain every nontrivial character with $D_{b\chi}(x_0)\ge\epsilon$, where
\begin{equation*}
 P_\chi\nu=|G_b|^{-1}\sum_{g\in G_b}\chi(g)T_g\nu,\qquad
 D_{b\chi}(x)=\|P_\chi\nu_{b,x}\|_1.
\end{equation*}

\medskip\noindent \textbf{Local stochastic flips.} Fix $0<t<1$. Call $g\in G_b$ \emph{simulable} at strength $t$ if a random subset $Z\subseteq B_b$ satisfies $[Z]=g$ almost surely and $\Pr[I\subseteq Z]\le t^{|I|}$ for every $I\subseteq B_b$. We identify sets with their binary indicators. Let $U_b(t)$ be the span of the simulable shifts. Retain a basis of characters of $G_b/U_b(t)$, pulled back to $G_b$.

Write $J_{\rm iid}(s)$ and $J_{\rm LS}(s)$ for the respective numbers of retained characters with $\chi(z_b(s))=-1$, counting occurrences across blocks. A block of rank zero contributes nothing. In the LS test each block with $z_b(s)\notin U_b(t)$ contributes between one and $K$, so the basis choice changes the count by at most a constant factor. For independent flips also define the negative log affinity per pass,
\begin{equation*}
 W_x(s)=\sum_b-\log\mathcal A(\nu_{b,x},T_{z_b(s)}\nu_{b,x}).
\end{equation*}

\medskip\noindent \textbf{Theorem 2 (Readout and duration).} Suppose the block signal ranks are uniformly bounded and (4.1) holds. Then
\begin{equation*}
\begin{aligned}
 \text{joint LS recovery}
 &\iff \exists\,t\quad\mathsf{Lin}(rJ_{\rm LS}),\\[2pt]
 \exists\,x_0,\epsilon\quad\mathsf{Lin}(rJ_{\rm iid})
 &\Longrightarrow \text{independent recovery},\\
 \text{independent recovery}
 &\Longrightarrow \exists\,x\in(0,1/2)\quad\mathsf{Lin}(rW_x).
\end{aligned}
\tag{4.2}
\end{equation*}

The test parameters are constant along the family. The LS equivalence also holds when only the report flips may be correlated, with all other faults following the independent circuit law independently of the flip vector. When $r$ is bounded, all three conditions in the last two lines are equivalent. In particular, a bounded window of the stated block ranks can be treated as one pass, for which (4.1) is automatic.

Both sufficient conditions hold without (4.1). The deterministic decoders achieve $\delta\le e^{-b\tau}$ and $\rho\le Cq^\gamma$ uniformly over initial gauge states for sufficiently small $p,q$. The optimizations within a block may take exponential time.

\subsection{What repetition can reveal}

\medskip\noindent \emph{Proof of Theorem 2.} Under (4.1), the ideal record plus independent report flips has a product law across blocks and passes. Conditional on a quotient class, the raw string is uniform there for either input. Thus the affinity in (3.2) gives $W=rW_q$, proving the independent necessary condition.

Let $D$ now bound site participation over an entire pass and retain the weight bound $w$. An error of weight $a$ affects at most $Da$ blocks per pass. Every shift in $G_b$ can be represented by at most $KD$ raw flips, since the images of single-site Paulis span $G_b$ and a basis needs at most $K$ of them. Projection and convolution with common noise can only increase affinity by Cauchy--Schwarz. Thus each block affinity at rate $x$ is at least $\alpha_x=z_x^{KD}$, with $z_x=2\sqrt{x(1-x)}$.

Suppress $b$ and suppose $\chi(z)=-1$. The identities $P_\chi T_z=-P_\chi$ and $(I-T_z)/2=\sum_{\psi(z)=-1}P_\psi$, together with $\ell^1$ contraction of $P_\chi$, give
\begin{equation*}
 D_\chi(x)\le \mathrm{TV}(\nu_x,T_z\nu_x)
 \le\sum_{\psi(z)=-1}D_\psi(x).
\tag{4.3}
\end{equation*}

For $\mathcal A\ge\alpha_x$, we have $-\log\mathcal A\le (1-\mathcal A)/\alpha_x\le\mathrm{TV}/\alpha_x$. Taking $x_0=x$ and $a=\mu(s)$ in (4.3) gives
\begin{equation*}
 W_x(s)\le\alpha_x^{-1}\big(J_{\rm iid}(s)+2^K\epsilon Da\big).
\end{equation*}

If $r$ is bounded, choosing $\epsilon$ sufficiently small absorbs the second term into the linear lower bound for $rW_x$. Conversely, the classical fidelity bound \cite{r29} gives $\mathrm{TV}\le\sqrt{1-\mathcal A^2}\le\sqrt{-2\log\mathcal A}$. Each block with a changing retained character contributes at least $\epsilon^2/2$ to $W_{x_0}$ and at most $2^K$ to $J_{\rm iid}$. This proves equivalence of the independent tests for bounded $r$. For growing $r$, the discarded signs may contribute an appreciable total over many passes.

For LS necessity choose $t$ small enough that $q=(K+1)t$ permits the comparison after (3.2). In each block choose a basis of $U_b(t)$ from the simulable shifts. Independently for each basis vector, draw a simulating set and apply it with probability $1/2$. Add independent rate-$t$ flips and make all draws independently across blocks and passes. For $j$ specified flipped bits, assigning each bit to one contributing set or to the additional noise gives at most $(K+1)^j$ choices. Each assignment costs at most $t^j$ by independence between sources. This gives (2.2) with the remaining circuit faults left independent at their original rates.

The chosen shifts sum to a uniform element of $U_b(t)$ before the added noise. The quotient law is therefore invariant under $U_b(t)$. Its affinity with its translate by $z_b(s)$ is one when $z_b(s)\in U_b(t)$ and at least $\alpha_t$ otherwise. Hence $W(s)\le r\log(1/\alpha_t)J_{\rm LS}(s)$, and (3.2) proves necessity.

\subsection{Estimating the signs in each pass}

Let $P$ be the total Pauli error entering a pass, $F$ the net fresh Pauli added during it and $N$ the report displacement due to fresh faults within that pass. For an ideal string $y_*$ of the pass, support containment in Lemma 1 gives
\begin{equation*}
 Y_b=[(y+y_*)_b]=H_b(P)+[N_b].
\end{equation*}

Each fresh physical source affects at most $B$ coordinates of $(N,F)$, and each coordinate has at most $B$ possible sources, for a constant $B$ by bounded depth. The effect of earlier passes enters through $P$ alone.

\medskip\noindent \textbf{Lemma 4 (Estimating the retained signs).} In either noise model there is a deterministic estimator for the retained signs in each block. Write $m$ for the vector of all sign errors over all passes. For prescribed input sites $I$, fresh data sites with pass labels $J$ and sign positions $T$, the estimator satisfies
\begin{equation*}
 \Pr[I\subseteq\operatorname{supp}E,\ J\subseteq\operatorname{supp}F,\ T\subseteq\operatorname{supp}m]
 \le p^{|I|}(Cq^\gamma)^{|J|+|T|},
\tag{4.4}
\end{equation*}
where $F$ here collects the fresh data layers and $C,\gamma>0$ are uniform for sufficiently small $p,q$.

For independent faults the estimator for $\chi$ takes the sign of $(P_\chi\lambda_b)(Y_b)$, where $\lambda_b$ is the actual marginal law of $[N_b]$. With the equivariant tie rule of Appendix B.1, its error probability is $(1-\|P_\chi\lambda_b\|_1)/2$. The advantage used to select $\chi$ improves as the noise decreases. The proof bounds the projected norm of a convolution by the product of the individual projected norms. Even in a large block, each source affects only a bounded number of estimates, which lets us combine the individual error probabilities into the joint bound (4.4).

Under local stochastic noise the decoder knows only the fault bounds. A wrong class modulo $U_b(t)$ requires a difference of two flip sets whose shift cannot be simulated at strength $t$. Linear programming duality supplies a fractional cover of all sets with that shift. The decoder scores candidate explanations by the cover weights of subsets on which at least half the bits have flipped. If it chooses a wrong class, the true noise must itself have a large score. Appendix B.1 gives the independent-noise proof, and Appendix B.2 constructs the score and proves (4.4) for correlated faults.

\subsection{From inferred signs to a history}

\medskip\noindent \textbf{Lemma 5 (Sparsity of the selected checks).} In either test, the retained central Paulis have bounded weight and bounded site participation.

\medskip\noindent \emph{Proof.} If a site belongs to a retained check, some Pauli on that site reverses the sign. The corresponding raw displacement must meet the block. Since at most $D$ reports touch the site, its participation is at most $D2^K$. For a retained $A=A_{b\chi}$ choose one such Pauli at each site of $A$ and restrict the displacements to $B_b$. Their weights lie between one and $D$ and each report occurs in at most $w$ of them. Greedy selection gives at least $|A|/(Dw)$ disjoint displacements.

Generate independent flips of rate $x_0$ by replacing zero with a fair bit with probability $2x_0$ at each coordinate. If the replacement set covers any selected displacement, the conditional quotient law is invariant under a shift reversing $\chi$, and its character projection vanishes. Convexity gives
\begin{equation*}
 \epsilon\le D_{b\chi}(x_0)\le (1-(2x_0)^D)^{|A|/(Dw)}.
\end{equation*}

In the LS test, at least $|A|/(2^K Dw)$ disjoint displacements represent the same $g$ reversing $\chi$. If their number reached $t^{-D}$, choosing one uniformly would simulate $g$. Any nonempty subset with positive inclusion probability would have size at most $D$ and probability at most $t^D$. This contradicts triviality of $\chi$ on $U_b(t)$. $\square$

Index the selected checks by $A_i$ and write $\sigma_A$ for their commutation map. Lemma 4 supplies virtual measurements in pass $j$ of the form
\begin{equation*}
 y'_j=\sigma_A\Big(E+\sum_{i<j}F_i\Big)+m_j,
\end{equation*}
where $F_i$ is the net fresh Pauli of pass $i$. The history $(E,(F_i,m_i)_{i=1}^r)$ satisfies a joint LS bound at strengths $p,Cq^\gamma$ for some $C,\gamma>0$.

The selected checks need only distinguish errors up to the scale at which Lemma 3 is applied. For a difference of histories put $X_1=E$, $X_j=F_{j-1}$ for $j>1$ and $m_0=0$. Equal virtual records and the terminal condition on the selected checks give the sparse equations
\begin{equation*}
 \sigma_A(X_j)=m_j+m_{j-1}\quad(1\le j\le r),\qquad
 \sigma_A(R+F_r)=m_r.
\tag{4.5}
\end{equation*}

Summing gives $\sigma_A(\partial h)=\sigma_A(R)$. Define $\mu_A(v)=\min_{\sigma_A(P)=v}|P|$. A minimizer for $v$ also minimizes weight for its full syndrome, since that syndrome determines $v$. Hence $\mathsf{Lin}(rJ)$ with $J(s)=|\sigma_A(R_s)|$ gives $r|v|\ge\eta\mu_A(v)$ whenever $\mu_A(v)\le c\tau$.

Choose $j$ minimizing $|m_j|$ and put $u=m_j$, $v=\sigma_A(R)$. Then $u$ is the selected syndrome just before pass $j$, and $\sum_{i=j}^r F_i$ has selected syndrome $v+u$. The fresh weight is therefore at least
\begin{equation*}
 r|u|+\mu_A(v+u).
\end{equation*}

For $\mu_A(v)\le c\tau/2$, either $\mu_A(v+u)\ge\mu_A(v)$ or $\mu_A(u)\le c\tau$. In the second case the linear bound and the triangle inequality give a cost at least $\min(1,\eta)\mu_A(v)$.

Apply (3.4) to the virtual record with zero ideal string and equations (4.5). In Lemma 3 choose $R$ lightest for the framed $\sigma_A$ syndrome. Equations (4.5) allow every input-only or output-only change of zero selected syndrome, so both optimality comparisons hold with $\mu_A$ and the cost bound just proved. For the gauge conclusion, any Pauli $P$ of weight at most $c\tau$ with $\sigma_A(P)=0$ has $J(\sigma(P))=0$. Since $\mu(\sigma(P))\le |P|$, the original linear bound forces $\sigma(P)=0$, and distance places $P$ in $\mathcal G$. Applying this to each small component with cutoff $\lfloor c\tau/2\rfloor/(b_0+2)$ gives (2.1) for the original code and completes the proof of Theorem 2. $\square$

Appendix B.3 removes the rank bound for bounded windows in which the number of minimal informative parities through a report grows subexponentially with parity length. In that case short parities give an exact test for all three noise models.

\section{Repeated check lists and optimal round counts}

Redundant stabilizer measurements can protect a syndrome against measurement faults \cite{r30,r31}, and both the choice and order of measurements can affect the number needed to tolerate a prescribed number of faults \cite{r32}. For gauge measurements, two kinds of product are useful. A product equal to a center generator reveals a syndrome sign, while a product equal to the identity constrains the possible report errors. Keeping both in the history equations gives a bound even when several signs share reports.

Let $\mathcal M$ be a list of gauge checks of bounded weight and participation. Fix a one-round order in which each generator in $H$ is a product within a commuting batch. Write $B$ for the binary matrix of these products and $T$ for a selection of within-batch products equal to the identity up to sign. Assume both matrices have bounded row and column weights. Known signs cancel when we compare histories. If $\sigma_{\mathcal M}(P)$ lists the commutation bits of $P$ with $\mathcal M$, then $B\sigma_{\mathcal M}=\sigma$ and $T\sigma_{\mathcal M}=0$. Define
\begin{equation*}
 \chi_{\rm loc}(s)=\min_{Bz=s,\,Tz=0}|z|,\qquad
 \chi(s)=\min_{\sigma(P)=s}|\sigma_{\mathcal M}(P)|.
\tag{5.1}
\end{equation*}

The first minimum allows any report changes consistent with the chosen products. The second restricts them to changes induced by a single data Pauli. Hence $\chi_{\rm loc}\le\chi$.

\medskip\noindent \textbf{Theorem 3 (Repeated check lists).} For $r$ complete passes in the fixed order and every attainable syndrome $s$,
\begin{equation*}
 \min_u\{r\chi_{\rm loc}(u)+\mu(s+u)\}
 \le\mathsf D_{\mathcal W}(s)\le
 \min_u\{r\chi(u)+\mu(s+u)\},
\tag{5.2}
\end{equation*}
where $u$ ranges over attainable syndromes. For a prescribed order the left side equals $\mathsf D_{\mathcal L}(s)$ for a sparse relaxation. Consequently $\mathsf{Lin}(r\chi_{\rm loc})$ suffices for joint LS and coherent recovery. Independent recovery requires $\mathsf{Lin}(r\chi)$ even for adaptive choices of order, omissions, Pauli updates and stopping time, provided each list entry is used at most once per round and the controller stops within $r$ rounds. For $r$ complete direct measurements of $H$, the two criteria coincide at (1.1) and the exact cost is
\begin{equation*}
 \mathsf D_{\mathcal W}(s)=\min_u\{r|u|+\mu(s+u)\}.
\tag{5.3}
\end{equation*}

The two terms in (5.3) correspond to hiding an incoming syndrome $u$ throughout the window and changing the data after the last measurement.

\medskip\noindent \emph{Proof.} For a difference of histories set $X_1=E$, $X_j=F_{j-1}$ for $j\ge2$ and $M_0=0$. Use the equations
\begin{equation*}
 \begin{aligned}
 \sigma(X_j)&=B(M_j+M_{j-1}),\qquad TM_j=0 &&(1\le j\le r),\\
 \sigma(R+F_r)&=BM_r.
 \end{aligned}
\tag{5.4}
\end{equation*}

An invisible change must satisfy $BM_j=\sigma(E+\sum_{i<j}F_i)$, since gauge measurements preserve the center. Differencing these equalities gives the first equations. The identity products give the second, and the last enforces the terminal syndrome. Thus (5.4) defines a sparse relaxation $\mathcal L$.

Choose a pass $j$ minimizing $|M_j|$ and write $u=BM_j$. The flips cost at least $r|M_j|$, and the sum of the data changes $F_j,\ldots,F_r$ has syndrome $s+u$. This gives the left bound. To attain it in $\mathcal L$, take $E=R_u$, repeat a minimizing $z$ for $\chi_{\rm loc}(u)$ in every pass and put the only fresh data change $R_{s+u}$ in $F_r$. For the right bound take $E$ attaining $\chi(u)$ instead and set $M_j=\sigma_{\mathcal M}(E)$ throughout. Then $Lh=0$.

Suppose $\mathsf{Lin}(r\chi_{\rm loc})$ holds with constants $c,\eta$. For $\mu(s)\le c\tau/2$, any $u$ with $\mu(s+u)<\mu(s)$ has $\mu(u)\le c\tau$. The triangle inequality therefore gives $\mathsf D_{\mathcal L}(s)\ge\min(1,\eta)\mu(s)$, and Theorem 1 applies.

For necessity put $P=R_s$ and choose $P'$ attaining $\chi(s)$. Since $P+P'\in\mathcal S^\perp=\mathcal G+\mathcal G^\perp$, some $g\in\mathcal G$ gives $Q=P+g$ with $\sigma_{\mathcal M}(Q)=\sigma_{\mathcal M}(P')$. For maximally mixed gauge the two input states with errors $E$ and $E+P$ are related by conjugation by $Q$.

Presample independent readout flips for every entry of every round, including unused entries. Translate $E$ by $P$ and toggle the flips of entries anticommuting with $Q$. On each common branch keep all other physical fault labels fixed. Through a completed batch these labels induce the same Pauli and report shifts on both histories. By the projector identity, true outcomes differing by the commutation bits of $Q$ have equal conditional probabilities and leave the states related by $Q$. The reports agree, so the same controller coins give the same next batch, Pauli updates and stopping decision. This proves the pairing by induction. Its affinity is $a_p^{\mu(s)}z_q^{r\chi(s)}$, since the unused flips are paired as well. Lemma 2 and the comparison after (3.2) imply $\mathsf{Lin}(r\chi)$. This argument needs only the list $\mathcal M$. For $\mathcal M=H$ take $B=I$ and $T$ empty. Then $\chi_{\rm loc}(u)=\chi(u)=|u|$, so (5.2) gives (5.3). $\square$

\subsection{Local stabilizers in two and four dimensions}

For the adaptive lower bounds let $H^+$ contain every nonidentity stabilizer within the allowed diameter, with as many copies as the per-round participation cap permits. Bounded lattice occupancy and fixed diameter leave at most a constant number of such Paulis through each site. We use $\mathcal M=H^+$ for the converse and repeat the usual generators for the construction, assuming the diameter and participation limits permit those generators.

\medskip\noindent \textbf{Two dimensions.} The strings of the toric and surface codes \cite{r33,r34} suggest a lower bound that holds far beyond these examples. Locality constrains both the code parameters \cite{r35} and the cost of building a logical operator \cite{r36}. For stabilizer codes with local generators on a square lattice with open or periodic boundaries, the optimal duration is $\Theta(\tau)$. The energy-barrier theorem of Bravyi and Terhal \cite[Theorem 2]{r36} gives a path of single-site Pauli steps from the identity to a nontrivial logical with only $O(1)$ violations of $H^+$ at every step. For bounded occupancy one can expand each site to a constant-size cell, fix unused qubits by single-site $Z$ checks and project the path back.

Weight modulo stabilizers changes by at most one per step and ends at or above $d$. At its first visit to $t=\lfloor c\tau\rfloor<d/2$, the syndrome $s$ has $\mu(s)=t$. A lighter explanation would differ from a weight-$t$ representative by a zero-syndrome Pauli of weight below $d$, hence by a stabilizer. Thus $\chi(s)=O(1)$ and Theorem 3 forces $r=\Omega(t)$. Conversely, $\lceil\tau\rceil$ passes suffice since every nonzero syndrome has weight at least one.

The diameter and participation bounds matter here. High-weight checks can expose the interior of a string \cite{r37}, and numerical simulations show that dynamic check choices can improve sliding-window decoding at bounded check weight \cite{r38}. The lower bound concerns the scaling with $\tau$ at uniformly bounded diameter and participation.

\medskip\noindent \textbf{Four dimensions.} The periodic toric code with qubits on faces of a side-$L$ lattice has optimal duration $\Theta(\sqrt\tau)$. A $Z$ support is a binary two-chain with edge boundary, and the $X$ sector has the dual description \cite{r2}. Projection onto a coordinate two-torus sends cells losing dimension to zero, commutes with boundary and cannot increase weight. Since the coordinate two-tori form a homology basis, any nontrivial cycle projects onto a full two-torus for some choice of coordinates. The coordinate tori attain this bound, giving $d=L^2$.

A square of side $j=\lfloor\sqrt{c\tau}\rfloor$ has boundary length $4j$ and minimum filling weight $j^2$. A projected filling is either the square or its complement, and $j^2<L^2/2$. Each sector of a bounded-diameter stabilizer is a cycle in a contractible box of bounded side for large $L$. It bounds there, so a violated check of $H^+$ must lie within bounded distance of a violated standard generator. Only $O(j)$ checks can respond to the square, forcing $r=\Omega(j)$.

Conversely, write $u=|s|$ for the standard syndrome with $\mu(s)\le\tau$. If $u\ge L$, then $u\ge\sqrt{\mu(s)}$. Otherwise decompose its two even edge sets into closed walks of lengths $j_i<L$. Each lifts to a closed walk on the infinite lattice. Sorting the steps by coordinate takes at most $j_i^2$ interchanges of steps along distinct axes, each adding one plaquette boundary. The final coordinate blocks cancel as binary chains on lines. Projecting the fillings back gives $\mu(s)\le\sum_i j_i^2\le u^2$. Thus $\lceil\sqrt\tau\rceil$ passes suffice by Theorem 3.

The $\Theta(\sqrt\tau)$ duration concerns the physical residual in (2.1). In memory studies of the four-dimensional toric code \cite{r39,r40}, a sustainable logical threshold can accommodate a residual membrane of area $a$ caused by faults along a boundary of length $O(\sqrt a)$. Equation (2.1) requires exponential suppression in the number of specified data sites, which brings the area itself into (1.1).

\subsection{Three-body subsystem surface checks}

The periodic subsystem surface code \cite[Sec. II]{r41} has qubits on the vertices and edges of an $L\times L$ square torus. A triangle uses one plaquette corner and the two edges meeting there. Southwest and northeast triangles carry $X$, southeast and northwest triangles $Z$. The two like-axis triangles multiply to the corresponding plaquette stabilizer. We group the triangles by axis as in the $ZX$ schedule \cite{r16} and implement each group as a complete batch. The pair products are disjoint in the record, so $\chi_{\rm loc}(s)=|s|$ with $T$ empty.

The optimal duration is $\Theta(\tau)$ even allowing adaptive triangle queries. The upper bound follows from the pair products. For the converse let $v_i=(i,0)$ and let $e_i$ join $v_i$ to $v_{i+1}$. For $1\le j<L/2$ the string $\prod_{i=1}^j X_{v_i}X_{e_i}$ reverses only the southeast triangles of the plaquettes with lower left corners $(0,0)$ and $(j,0)$. Each factor $X_{v_i}X_{e_i}$ cancels its northwest response and advances one southeast defect by one column. The syndrome has $\mu(s)=j$, since each single-site $X$ or $Y$ links two $Z$ defects at horizontal separation at most one, and $X$ errors on the $j$ intervening vertical edges attain the bound. Apply Theorem 3 with $j=\lfloor c\tau\rfloor$ and $d=L$.

If the four individual triangles on every plaquette are measured in the order $XZXZ$, the entire record is uniform for maximally mixed gauge, however many passes are made. Different plaquettes commute and each carries one gauge qubit. Every switch of axis gives a fresh fair bit, including the switch across a pass boundary. By Lemma 1 the record stays uniform conditional on Pauli faults. This loss of information occurs when the axis switches \emph{between the two factors} of each plaquette stabilizer.

\section{Moving one measurement on the intertwined toric code}

The original gauge checks of the intertwined toric code have weight at most four \cite[Sec. II]{r1}. Section 6.1 shows how moving one such check can erase a syndrome sign. In Section 6.2 we add a row of pair checks so that every sign remains visible. Section 6.3 then isolates how the spacing of the early measurements affects the cost of hiding a sign.

\subsection{The original checks}

Take a cubical slab $(\mathbb Z/L\mathbb Z)^2\times[0,L]$, $L\ge4$, with the left and right end tori at $0$ and $L$. Put qubits on all edges $E_{\rm lat}$ and on the faces $F_{\rm lat}$ outside the two end tori. Each of the $2L^2$ right edges $e$ belongs to a unique retained face $f(e)$. Following \cite[Sec. II.C, Eqs. (11)--(13)]{r1}, use the gauge checks
\begin{equation*}
\begin{aligned}
 U_e&=\begin{cases}X_eX_{f(e)} & e\text{ on the right},\\ X_e&\text{otherwise},\end{cases}
 & B_e&=\prod_{f\in F_{\rm lat}:\,f\supset e}X_f,\\[4pt]
 Z_f&\quad(f\in F_{\rm lat}), & B_f&=\prod_{e\subset\partial f}Z_e.
\end{aligned}
\end{equation*}

Here $U_e$ is measured on every edge, whereas $B_e$ is included only for edges in neither end torus. The single-qubit checks $Z_f$ run over retained faces and the plaquette checks $B_f$ over all faces, including both end tori.

The center list $H$ consists of the vertex and cube operators
\begin{equation*}
 A_v=\prod_{e\ni v}X_e,\qquad
 A_c=\left(\prod_{f\in F_{\rm lat}\cap\partial c} Z_f\right)
 \begin{cases} B_{f_c} & c\text{ has a right face }f_c,\\ I & \text{otherwise}.\end{cases}
\end{equation*}

We infer these signs from the gauge checks. The product of the $U_e$ incident on $v$ gives $A_v$ except at a right vertex, where one more factor $B_{e_v}$ cancels the face operators. Here $e_v$ is the unique inward edge at $v$.

\medskip\noindent \textbf{Chains and code parameters.} The slab has $3L^3+2L^2$ edges and $3L^3-L^2$ retained faces. The dual slab has cube centers as vertices, retained faces as edges and primal edges in neither end torus as plaquettes. Let $K$ send each right edge $e$ to the dual edge of $f(e)$ and all other edges to zero. Modulo the $Z_f$ a $Z$ support reduces to its primal edge chain. Modulo the $U_e$ an $X$ support $(x_E,x_F)$ reduces to the dual chain $x_F+Kx_E$. Neither reduction increases sector weight. The two boundaries give the vertex and cube syndromes, respectively, and $B_f,B_e$ add plaquette boundaries.

To verify that $H$ generates the center, consider an $X$-type central Pauli. Commutation with the $Z_f$ leaves only an edge part $a$, which is a cocycle by commutation with the $B_f$. Gauge membership makes $Ka$ a dual boundary. On the right torus $Ka$ is Poincar\'{e} dual to the restriction of $a$. Since both slabs retract onto their right tori, this restriction is cohomologically trivial and $a$ is a coboundary, generated by the $A_v$. Similarly, commutation with the $U_e$ forces a central $Z$ Pauli to have form $(K^{\mathsf T}b,b)$. Now $b$ is a dual cocycle by the $B_e$, and $K^{\mathsf T}b$ is a primal boundary by gauge membership. The same argument on the right torus gives a product of $A_c$. The two sectors separate, and each has just the one relation given by the product over all vertices or all cubes.

Each dressed logical sector is therefore the first homology of its slab, of dimension two. A nontrivial cycle projects onto a full periodic circle in some direction, and straight loops have length $L$. Thus $k=2$, $d=L$, and the center has rank $2L^3+L^2-2$.

\medskip\noindent \textbf{Theorem 4 (Order and duration).} Measuring all $Z$ checks and then all $X$ checks of the original list gives one-pass recovery. Moving a single left-edge $X_e$ between the left $B_f$ and the remaining $Z$ checks forces
\begin{equation*}
 2p/3\le\delta+w_H\rho
\tag{6.1}
\end{equation*}
under independent circuit faults for every number of passes, even with known initial gauge. On the fixed list augmented by the pair checks of Section 6.2, all orders defined there reveal every center sign and have the same detector rank at each fixed pass count. For the order with $\ell$ consecutive early measurements and the remaining early measurements isolated, the optimal duration is
\begin{equation*}
 r_{\rm opt}(\ell,\tau)=\Theta(\min\{1+\ell,\tau\}).
\tag{6.2}
\end{equation*}

The constructions tolerate both joint LS and local coherent faults, while independent circuit faults already suffice for the lower bounds.

\medskip\noindent \emph{One-pass recovery.} Use the vertex and cube products above for $B$ in (5.1). For $T$ take the products of the $B_e$ around interior vertices and the products of the $B_f$ around cubes except those touching the left end. These identities will also be available after reordering.

Consider a report change $z$ with $Tz=0$ and $|z|<L-1$. We construct a data Pauli of syndrome $Bz$ by treating the two ends separately.

\begin{itemize}
\item The changed $B_e$ form a primal edge chain with even degree at every interior vertex. Keep the components touching the right torus. None reaches the left torus, so their boundary is precisely the set of right vertices with changed $B_{e_v}$.
\item The changed $B_f$ on retained faces form a dual edge chain. At every cube away from the left end its boundary bit is zero except at right cubes, where it equals the change of $B_{f_c}$ by the cube identity. Keep the components touching the rightmost layer of cube centers. The leftmost layer is $L-1$ steps away, so the retained boundary consists exactly of those right cube contributions.
\end{itemize}

Add the changed $U_e$ to the primal chain and the changed $Z_f$ to the dual chain. Placing $Z$ on the first chain and $X$ on the second now gives the full syndrome $Bz$. The total length is at most $|z|$, since each edge used costs a distinct report. Hence $\chi_{\rm loc}(s)\ge\mu(s)$ whenever $\mu(s)\le L-1$, and Theorem 3 gives one-pass recovery.

\medskip\noindent \emph{Loss of one sign.} Measure the left plaquettes first and move one $X_e$ immediately after them. Put $P=Z_e$, which reverses the two adjacent $A_v$, and choose $g=B_{p_0}$ on a left plaquette incident to $e$. The first batch fixes $g$. After $X_e$ the other five $B_f$ checks of the cube adjoining $p_0$ once again fix $g$, since their product equals $g$.

On an ideal branch the two inputs related by $P$ remain related by $P$ through the first batch. They are then also related by $Pg$ up to phase. This product commutes with $X_e$ and the remaining $Z$ checks. Once $g$ is fixed again we may revert to $P$, which commutes with every remaining $X$ check. Thus the branch operator obeys $K_yP=\pm P K_y$, with a sign determined by the two eigenvalues of $g$. The identity holds for arbitrary inputs.

Condition on common circuit Pauli faults after entry. Propagation to the end of a pass only shifts the branch labels and adds a common output Pauli, preserving the relation up to phase. It therefore iterates. Conditional on the other input sites, the report laws coincide within each of the pairs $(I,Z)$ and $(X,Y)$ at $e$, yet the required frame bit at either endpoint is opposite. The smaller mass in each pair is $p/3$. A wrong bit on $\mathsf{Good}$ forces the representative to touch the chosen endpoint check. The union bound over its support gives (6.1).

For this physical gauge group even adaptive measurements of gauge Paulis of weight at most three obey (6.1). The edge part of the $Z$ component of any gauge Pauli is a sum of plaquette boundaries. If nonempty it contains a cycle of length at least four. Thus every allowed measurement commutes with a single $X_e$ on a right edge, which reverses two right cube signs. Pairing inputs by this $X_e$ gives the same bound on either cube.

\subsection{Restoring the missing signs}

Choose a straight periodic row of left edges $e_0,\ldots,e_{L-1}$ and write $v_i$ for the vertex between $e_{i-1}$ and $e_i$, with indices modulo $L$. Add the checks
\begin{equation*}
 W_i=U_{e_{i-1}}U_{e_i}=X_{e_{i-1}}X_{e_i}.
\end{equation*}

Fix $m_0=\lfloor L/4\rfloor$. For $0\le\ell\le m_0$, choose the early set $S$ to contain the first $\ell$ row edges and the $m_0-\ell$ edges at indices $\lfloor L/2\rfloor+2j$ for $0\le j<m_0-\ell$. The latter have late neighbors on both sides. Table 3 gives the order of the four batches. The measurements commute within each batch.

\begin{table}[htbp]
\small
\renewcommand{\arraystretch}{1.14}
\begin{tabularx}{\linewidth}{@{}lXp{.38\linewidth}@{}}
\toprule
\raggedright\arraybackslash \textbf{Batch} & \raggedright\arraybackslash \textbf{Measurements} & \raggedright\arraybackslash \textbf{Information obtained} \\
\midrule
\raggedright\arraybackslash 1 & \raggedright\arraybackslash Left $B_f$ & \raggedright\arraybackslash Initial left plaquette signs \\
\raggedright\arraybackslash 2 & \raggedright\arraybackslash $U_e$ for $e\in S$ & \raggedright\arraybackslash Early single-edge outcomes \\
\raggedright\arraybackslash 3 & \raggedright\arraybackslash All other $B_f$ and all $Z_f$ & \raggedright\arraybackslash New left plaquette signs and $A_c$ \\
\raggedright\arraybackslash 4 & \raggedright\arraybackslash Remaining $U_e$, all $B_e$, all $W_i$ & \raggedright\arraybackslash $A_v$ \\
\bottomrule
\end{tabularx}\par\smallskip
\textbf{Table 3. A pass on the augmented slab.} The set $S$ specifies which single-edge measurements precede the second determination of the left plaquette signs. The list and the number of early measurements stay fixed as $\ell$ varies.\end{table}

At $v_i$ replace the two row factors in $A_{v_i}$ by $W_i$. Each center generator is then a product within one batch. Each check occurs once and has weight at most four, bounded diameter and bounded participation. The coloring in Section 2.1 gives a constant-depth local circuit.

\medskip\noindent \textbf{Detector rank.} A detector is a parity fixed on all ideal branches for arbitrary physical input. We compare the schedule above with the grouped order on the \emph{same augmented list}, in which all $U_e$ are late. Moving $m_0$ singletons introduces exactly $2m_0$ free bits per pass.

To see this, let $P_a,Q_z,T_b$ be the projectors for batches 1, 3 and 4. Write $x$ for the batch-2 outcomes and $X(u)$ for the product of early singletons selected by a bit string $u$. Batch 3 determines the left signs $Cz$ by the five-face products. If $D_i u$ lists the commutations of $X(u)$ with batch $i$, then $D_1=CD_3$. The left plaquettes on one chosen side of the early edges give an identity submatrix of $D_1$.

Expand the second projector in the $X(u)$. In $T_b Q_z X(u)P_a$ only a term satisfying $a=Cz+D_1u$ can survive, so $u$ is unique on every nonzero branch. Its branch operator is
\begin{equation*}
 2^{-m_0}(-1)^{x\cdot u}X(u)T_b Q_{z+D_3u}.
\end{equation*}

Batch 4 fixes every row singleton via the $W_i$ and any late singleton, so $X(u)$ acts here by a sign. The remaining projectors describe the grouped branch with redundant outcomes suppressed. Conversely, for any grouped branch with batch-3 label $z'$ and any $x,u$, take $z=z'+D_3u$, $a=Cz'$ and the same $b$. This gives a linear bijection of supports, with the same normalized output up to phase, so it composes over passes.

There are $4L^3$ gauge qubits by the code parameters above. In the grouped order the two CSS batches measure complementary complete Pauli bases on these qubits in each center sector. Starting maximally mixed on the code, they supply $8L^3$ free bits per pass. A maximally mixed physical input additionally supplies $2L^3+L^2-2$ independent center signs once, and its support contains every possible ideal record. Counting the $U_e,B_e,Z_f,B_f$ and $W_i$ gives $12L^3+L$ reports per pass. The detector rank is therefore
\begin{equation*}
 r(4L^3+L-2m_0)-(2L^3+L^2-2).
\end{equation*}

Restricting the input to the code gives parity rank $r(4L^3+L-2m_0)$. Both ranks depend on how many measurements move, independently of their spacing.

\subsection{The exact interval cost}

A string along the row reverses two endpoint pairs. Each late singleton on the string adds one more visible change. For an integer $1\le t<L$, define the minimum number of such changes per edge by
\begin{equation*}
 h_S(t)=
 \min_{\substack{I\text{ cyclic row interval}\\
 1\le |I|\le\min(t,\lfloor L/2\rfloor)}}
 \frac{2+|I\setminus S|}{|I|}.
\end{equation*}

In the effective history coordinates of (2.5), with the sparse relaxation $\mathcal L$ specified below, we have
\begin{equation*}
 \min_{1\le\mu(s)\le t}\frac{\mathsf D_{\mathcal L}(s)}{\mu(s)}
 =\min_{1\le\mu(s)\le t}\frac{\mathsf D_{\mathcal W}(s)}{\mu(s)}
 =\min\{1,rh_S(t)\}.
\tag{6.3}
\end{equation*}

Equation (6.3) counts effective report and data changes after propagation, so one circuit fault can contribute several units of cost.

\medskip\noindent \emph{Upper bound.} Take $P=\prod_{e\in I}Z_e$. Its syndrome has minimum weight $|I|$ by projection onto the row circle. In the branch argument for (6.1) choose $g$ to be the product of the left plaquettes on the chosen side of $I\cap S$. Then $Pg$ commutes with all early singletons. After batch 3 the relation reverts to $P$, so only the two endpoint pairs and the $|I\setminus S|$ late singletons change. Flip these reports in each pass to hide $P$, or introduce $P$ at the last data contacts. Minimizing over $I$ gives the upper bound.

\medskip\noindent \emph{Local constraints.} Use (5.4) with the center products of Section 6.2 and the two families of identities in Section 6.1. To those identities add a test for each pair $e_i,e_j$ of successive late edges along the path $e_\ell,\ldots,e_{L-1}$,
\begin{equation*}
 U_{e_i} U_{e_j}\prod_{k=i+1}^{j}W_k=I.
\tag{6.4}
\end{equation*}

For $\ell=0$ take successive late edges cyclically, lifting $j>i$ across the cut. For $\ell>0$ both ends of the path are late and we omit the test across the early cluster. All included gaps satisfy $j-i\le2$, and the tests have bounded incidence.

\medskip\noindent \emph{Lower bound.} In a solution of (5.4) with output syndrome $s$, let $z$ be the lightest readout slice and $u=Bz$. By the proof of Theorem 3 the fresh cost is at least $r|z|+\mu(s+u)$. If $|z|\ge L-1$ this already covers $\mu(s)\le t$. Otherwise write $a,b$ for the numbers of changed late row singletons and pair outcomes, respectively, and put $c'=|z|-a-b$.

Apply the chain construction of Section 6.1, adding only the nonrow $U_e$ changes to the primal chain. With total length at most $c'$ the chains reproduce $u$ apart from the contribution of the $W_i$. Since $u$ is attainable, its vertex signs have even parity. The primal boundary also has even parity, so the $W_i$ changes sum to zero.

By (6.4) there are bits $x_i$ along the path, equal to the singleton changes on late edges, such that $x_{i-1}+x_i$ is the change of $W_i$ at each internal vertex. For $\ell=0$ the equations already close the cycle. Otherwise even parity gives a consistent extension through the cluster by successive addition. The two complementary row chains $x$ and $1+x$ have the same boundary, hence
\begin{equation*}
 \mu(u)\le c'+\min\{|x|,L-|x|\}.
\end{equation*}

Put $d'=\min\{|x|,L-|x|,t\}$. Then $\mu(s)\le\mu(s+u)+c'+d'$ by the triangle inequality, or directly by $\mu(s)\le t$ if the cutoff binds. For $d'>0$ the ones of $x$ form $b/2$ runs. Delete whole runs and shorten at most one until $d'$ edges remain. These intervals have at most $b$ endpoints in total and contain at most $a$ late edges. Applying the definition of $h_S(t)$ to each interval gives $a+b\ge h_S(t)d'$, also true for $d'=0$. Thus
\begin{equation*}
 r|z|+\mu(s+u)
 \ge r h_S(t)d'+r c'+\mu(s+u)
 \ge \min\{1,r h_S(t)\}\mu(s).
\end{equation*}

Since $\mathsf D_{\mathcal L}\le\mathsf D_{\mathcal W}$ this proves (6.3). In particular $h_S(m)=2/m$ for $1\le m\le\ell$, so the endpoint syndrome of $m$ consecutive early edges costs exactly $\min(m,2r)$.

Figure 1 compares two orders at $L=20$. With isolated early measurements, an interval of length $j\le5$ contains at most $\lceil j/2\rceil$ early edges. Its cost per edge is at least $(2+\lfloor j/2\rfloor)/j$, minimized at $j=5$ and attained by $e_{10},\ldots,e_{14}$. When all five early measurements are consecutive, the minimizing interval contains no late singletons.

\begin{figure}[htbp]\centering
\begin{equation*}
\begin{array}{cccccc}
 & e_0\text{--}e_4 & e_5\text{--}e_9 & e_{10}\text{--}e_{14} & e_{15}\text{--}e_{19} & h_S(5)\\[4pt]
 \text{(a)} & \circ\circ\circ\circ\circ & \circ\circ\circ\circ\circ
 & \underbrace{\bullet\circ\bullet\circ\bullet}_{2+2}
 & \circ\bullet\circ\bullet\circ & 4/5\\[9pt]
 \text{(b)} & \underbrace{\bullet\bullet\bullet\bullet\bullet}_{2+0}
 & \circ\circ\circ\circ\circ & \circ\circ\circ\circ\circ
 & \circ\circ\circ\circ\circ & 2/5
\end{array}
\end{equation*}
\par\small\raggedright \textbf{Figure 1. Boundary schedules with equal detector rank.} Filled circles mark early $X$ measurements and open circles mark late ones on a periodic row. Both orders lose ten independent detectors per pass relative to the grouped order. Each brace marks a minimizing interval. Its label counts the two endpoint pair signs plus the late singleton signs reversed by a $Z$ string on that interval. The string changes $W_{10},W_{15},U_{e_{11}},U_{e_{13}}$ in (a) and only $W_0,W_5$ in (b).\end{figure}

\medskip\noindent \emph{Duration.} Each interval contains at most $\ell$ edges of the cluster. Each isolated early edge has a late successor, which also lies in the interval unless the early edge comes last. Hence $|I|\le\ell+2|I\setminus S|+1$, giving $h_S(t)\ge1/[2(1+\ell)]$. Also $h_S(t)\ge2/t$. Taking $t=\lfloor c\tau\rfloor$ in (6.3), Theorem 1 gives recovery in $\min\{1+\ell,\lceil\tau\rceil\}$ passes.

For necessity, take $m=\min(\ell,\lfloor c\tau\rfloor)>0$ consecutive edges in the cluster. Translating the input by their $Z$ string and toggling only the two endpoint pair flips each pass gives affinity $a_p^m z_q^{2r}$. The branch argument applies even with known gauge and common circuit Pauli faults. Lemma 2 and the comparison after (3.2) force $2r\ge\eta m$ for suitable $c,\eta>0$. Together with $r\ge1$ this proves (6.2). $\square$

\section{When correlations erase a sign at every duration}

We now hold the measurement order fixed and vary only the correlations between readout flips. Each path from a tree's root to its boundary reads the same check sign. Averaging the path products recovers that sign under independent circuit noise. Correlations confined to the private chain at the end of each path can erase it while preserving many low-order marginals.

\medskip\noindent \textbf{Base code.} Among the known asymptotically good quantum LDPC families \cite{r42,r43}, take a quantum Tanner code of length $n_0$ with its sparse CSS list $H$. We use the single-shot bound for Tanner decoding \cite{r44,r45} in its fixed-iteration form \cite[Fact 2.1, Eq. (2.6)]{r46}. To derive linear confinement at $\tau=d$, fix one CSS sector and let $e$ be a lightest explanation of its syndrome $s'$. Choose a fixed number of parallel decoding iterations with contraction factor $\alpha<1$ and measurement-error coefficient $\beta$. Feed the decoder measurement errors $s'$, so that it sees zero. Its output on zero is a stabilizer by the guarantee for a fault-free input. Since $|s'|=O(|e|)$, the same guarantee applies for $|e|$ below a fixed small fraction of $n_0$. As $e$ already minimizes weight modulo stabilizers, it gives
\begin{equation*}
 |e|\le\alpha |e|+\beta |s'|.
\end{equation*}

For the full syndrome $s$, each sector minimum is at most $\mu(s)$ and their sum is at least $\mu(s)$. With common constants for the two sectors, addition gives $|s|\ge(1-\alpha)\mu(s)/\beta$ whenever $\mu(s)$ is below a sufficiently small fixed fraction of $n_0$. Since $d\le n_0$, this is the required confinement bound.

\medskip\noindent \textbf{Tree measurements.} Choose a single-site Pauli $P$ detected by some base check. Replace all $b$ checks detecting $P$, where $1\le b\le v_H$, by separate trees. For each replaced check $A$, build a complete ternary tree of depth
\begin{equation*}
 h=\left\lfloor\tfrac12\log_3 n_0\right\rfloor\ge1
\end{equation*}
and extend each leaf by a private chain of $h$ edges. Each nonroot vertex is a new free gauge qubit. A pass consists of one round with two batches. First measure $X$ on all new qubits. Then measure the product of the endpoint operators on every edge, using $A$ at the root and $Z$ elsewhere. In this second batch also measure $Z$ at each chain end and measure every unreplaced check directly. These observables commute. We count the terminal $Z$ report as an edge to a fixed $+1$ boundary, so a root-to-boundary path contains $2h+1$ reports (Figure 2).

The center list remains $H$. Only boundedly many trees touch each base qubit, and the enlarged length is $n=n_0+O(bh3^h)=n_0+o(n_0)$. The logical dimension, dressed distance and $\mu$ are unchanged. This gives a bounded-degree circuit on the base check graph and trees, assuming access to the base checks.

\begin{figure}[htbp]
\centering\small
\treepanel{(a) Independent flips}{\multiput(77,24)(0,23){3}{\line(1,0){85}}}\hfill
\treepanel{(b) Correlated chain flips}{\multiput(77,23)(0,23){3}{\line(1,0){85}}\multiput(77,25)(0,23){3}{\line(1,0){85}}}
\par\smallskip\raggedright \textbf{Figure 2. Two noise laws on the same tree readout.} Each branch shown represents a path through the ternary tree to a leaf ($\bullet$), followed by its private chain to the final qubit ($\circ$) and a terminal $Z$ readout. In (a) the decoder averages the normalized products of all $3^h$ paths. In (b) the flips on each double line have fair parity under (7.2), independently across chains. The chain reports then carry no information about the sign at the leaf.\end{figure}

With maximally mixed gauge, the first outcomes are independent fair bits. Conditional on them, the second batch is sampled by assigning the incoming check sign to each root and an independent fair sign to each nonroot vertex, since either $X$ eigenstate gives uniform $Z$ outcomes. The ideal record for a fixed input error thus factors over trees, direct readings and first-batch bits. Each tree has signal rank one, with the root sign recovered by multiplying the reports on any root-to-boundary path. The terminal and edge measurements determine every nonroot $Z$ value at the end of the pass. The next $X$ batch therefore starts afresh, giving (4.1).

\medskip\noindent \textbf{Theorem 5 (Marginal order for tree readout).} In one pass, keep the independent circuit law except at the second-batch readouts within each tree. The tree flip vectors are independent of one another, of all remaining faults and of the ideal measurement randomness. For a given tree let $\mathcal P_\ell(q)$ consist of the flip laws agreeing with independent rate-$q$ flips on every set of at most $\ell$ reports. Let $Y$ be the tree's second-batch record and $a$ the sign at its root before fresh faults. Define the minimax error
\begin{equation*}
 e_\ell(q)=\inf_{\widehat a}\sup_{\nu\in\mathcal P_\ell(q)}
 \max_{a=\pm1}\Pr_{\nu,a}\{\widehat a(Y)\ne a\},
\end{equation*}
allowing randomized estimation. Let $B$ bound the number of reports affected by any fresh location and the number of possible sources per report. Set $L=2h+1$, $u=\lceil 6+32BLq\rceil$ and $m_*=2\lfloor qh/2\rfloor$. There exist $C,q_0>0$ depending only on $B$, with $Cq_0<1/2$, such that for $0<q<q_0$,
\begin{equation*}
\begin{aligned}
 e_\ell(q)&\le Cq &&(\ell\ge 2\min\{u,L\}),\\
 e_\ell(q)&=\tfrac12 &&(1\le\ell<m_*).
\end{aligned}
\tag{7.1}
\end{equation*}

The least positive marginal order guaranteeing $e_\ell(q)\le Cq$ is therefore $\Theta(1+qh)=\Theta(1+q\log n)$ for a single tree. In the upper regime one pass achieves physical recovery at $\tau=d$. In the lower regime a law satisfying (2.2) at strengths $p,q$ forces $2p/3\le\delta+w_H\rho$ for every decoder and every number of passes. In particular, independent faults allow single-shot recovery, whereas joint LS recovery fails at every duration.

\subsection{Recovering the root sign}

\medskip\noindent \emph{Proof.} Start with independent faults everywhere. For each root-to-boundary path $v$, let $Y_v$ be the product of the reported signs along it and $b_{iv}\in\{0,1\}$ the parity of the shifts induced on it by source $i$. Pauli propagation gives
\begin{equation*}
 aY_v=(-1)^{N_v},\qquad N_v=\sum_i b_{iv},\qquad
 t_v=\mathbb E[aY_v]=\prod_i(1-2\Pr[b_{iv}=1]).
\end{equation*}

The sum defining $N_v$ is over the integers. At most $BL$ sources contribute, each with probability at most $q$, so $t_v\ge e^{-4BLq}$ for $q\le1/4$. Following the averaging method for tree reconstruction \cite{r47}, estimate $a$ by the sign of
\begin{equation*}
 Z=3^{-h}\sum_v Y_v/t_v,
\end{equation*}
breaking ties arbitrarily. The weights use the known independent circuit law.

Although the bias of one path can decay exponentially with its length, two uniformly chosen paths typically share few error sources. Appendix C.1 bounds an exponential moment of the number of shared sources and obtains $\operatorname{Var}(aZ)=O(q)$ under independent faults.

To transfer the bound to the first regime of (7.1), we replace $(-1)^{N_v}$ in the analysis by a polynomial lower bound. The resulting normalized average has mean at least $3/4$ and variance $O(q)$. Its first two moments involve at most $2\min\{u,L\}$ readout bits at a time, so matching those marginals preserves the error bound for the original estimator. Appendix C.2 proves this claim and converts the root estimates into one-pass physical recovery.

\subsection{A law that defeats every repetition}

Put $t=1-2q$. We change the law on the $h$ edge flips of each private chain, leaving its terminal flip independent. In the lower regime of (7.1), $m_*\ge2$. Choose a uniform subset of chain edges conditional on its size $N$, with probability generating function
\begin{equation*}
 \mathcal B(z)=\mathbb E z^N=(1-q+qz)^h-t^h\left(\frac{1-z}{2}\right)^{m_*}.
\tag{7.2}
\end{equation*}

The binomial masses are nondecreasing up to $m_*\le qh$. Each affected coefficient of the original polynomial is therefore at least $(1-q)^h$. Its relative change is at most $\varepsilon_h=(t/(1-q))^h\le e^{-qh}\le e^{-2}$. Thus the coefficients are nonnegative and $\mathcal B(1)=1$. The identity $\mathcal B(-1)=0$ makes the flip parity fair.

For any prescribed $j$ edges, the probability of flipping them all is $\mathcal B^{(j)}(1)/(h)_j$, where $(h)_j=h!/(h-j)!$. Only the derivative of order $m_*$ changes, and it decreases because $m_*$ is even. All inclusion probabilities are therefore at most $q^j$. Inclusion--exclusion gives the independent law on every marginal of order below $m_*$. Take the chains independently, leave all remaining faults independent and repeat the law independently in each pass. The marginal identities extend to the full flip vector and (2.2) holds for all circuit locations.

Condition on the other fresh faults, which fix the additional report shifts. Given the sign at the entrance to a chain, its $h$ new vertex signs yield a uniform ideal string of $h+1$ reports subject only to their product being the entrance sign. The fair flip parity mixes the two product classes equally, making the chain reports uniform and independent of the entrance sign. Once the chain constraints disappear, the remaining ternary edges are independent fair signs for either root, since for fixed root their ideal values determine the ternary vertex signs bijectively. This proves $e_\ell(q)=1/2$ even for an estimator given the law.

The complete record also has identical laws for input errors $E$ and $E+P$. Common gate faults preserve their difference $P$ in every pass, the unreplaced checks commute with $P$, and (4.1) gives independence of the ideal records across passes. Every check that detects $P$ is a tree root, so the preceding argument removes the entire dependence on $P$. Fix the other input sites and all fresh faults except the private chain flips. Pair the four possible Paulis at the selected site by addition of $P$. For any replaced $A$, the desired frame bit $[\partial h,A]$ is opposite within each pair while the report distributions agree. The smaller prior masses in the two pairs sum to $2p/3$. On success a wrong bit forces the representative in (2.1) to meet the support of $A$, so
\begin{equation*}
 2p/3\le\delta+w_H\rho.
\end{equation*}

For fixed $p>0$, choose $q$ small enough that $w_H g(q)<p/3$ and then $n$ large enough that $m_*\ge2$ and $e^{-b(q)d}<p/3$. The inequality excludes joint LS recovery regardless of the number of passes.

Finally, $2\min\{u,L\}=O(1+qh)$ since $L=2h+1$. When $qh\ge4$, the lower regime excludes every positive order below $m_*\ge qh/2$ because $Cq<1/2$. When $qh<4$, order one already gives the required lower bound on the least positive order. This proves the claimed scaling uniformly in $q$ and $h$. $\square$

The simulated-shift test gives a shorter explanation of the obstruction. Flipping one uniformly chosen edge per private chain, independently across chains, simulates the root shift at strength $1/h$, since the path products specify the ideal coset.

The law (7.2) also excludes coherent recovery. On each chain its density relative to independent flips lies in $[1-\varepsilon_h,1+\varepsilon_h]$, so every flip probability conditional on a prefix is at most $q(1+\varepsilon_h)/(1-\varepsilon_h)\le 2q$. Sample flips in circuit order, retaining fresh orthogonal flags in the environment. At conditional probability $u$, the no-flip and flip amplitudes are $\sqrt{1-u}$ and $\sqrt u$. The isometry differs from the ideal embedding by norm $\sqrt{2-2\sqrt{1-u}}\le 2\sqrt q$, uniformly on the prefix register. This bound also covers independent fresh faults, and $\sqrt{2p}$ suffices at entry. Summing unrestricted locations back into isometries gives (2.3). Appendix A.2 would then convert coherent recovery into a stochastic residual bound contradicting the same paired-input inequality.

\section{Discussion}

For two orders of the same check list, a short error string can reveal a difference that the detector count misses. In Section 6 each late singleton along the string changes sign, whereas a string confined to the early cluster changes only the two endpoint pairs. Equation (6.3) turns this observation into an exact test by minimizing the number of changed signs per edge over all intervals up to a prescribed length.

The same comparison can be made in a circuit model before committing to a decoder. For a fixed order one can propagate commutation bits backwards, impose the resulting parity constraints on two histories and minimize the fresh weight for selected output syndromes. A sequence of invisible histories with $1\le\mu(s)=o(\tau)$ and fresh cost $o(\mu(s))$ would rule out recovery by Theorem 1. A positive result needs uniform control over a growing range of weights. The product identities of Section 6 provide this control without enumerating records.

The available couplings constrain the depth of each extraction round \cite{r48,r49}. When a later operation depends on the frame, its start time also depends on classical latency \cite{r50,r51}. The optimization in (3.4) isolates the quantum duration. Can a local decoder attain the same duration on the slab, with classical depth set by the separation of the late measurements?

A second question concerns weakly informative signs. Under independent noise, (4.2) leaves a gap for a growing number of passes. A sign too unreliable to retain in one pass may still contribute appreciable evidence over many passes. Is the accumulated negative log affinity sufficient for physical recovery when faults also change the data between passes? If a gauge sign persists across passes, how much evidence is lost by treating the passes separately?

The tree example highlights a separate issue for noise characterization. Matching single-report error rates can leave the root sign completely hidden. For this readout, the number of reports whose joint laws must be controlled to guarantee $O(q)$ root error grows as $1+q\log n$. Determining the corresponding order for other measurement networks would help identify which readout correlations matter for reuse.

\section*{Acknowledgements}

\medskip\noindent \textbf{AI disclosure.} The authors used OpenAI GPT-6.3 Astra to assist with manuscript preparation and review of the analysis and references, and OpenAI Codex for editorial revision and consistency checks. Both authors take responsibility for verifying the AI-assisted material and for the accuracy, originality and integrity of the work.

\section*{Data availability}

All results are analytical. The article gives the constructions, decoding rules and proofs in full. No external data or software are required to reproduce the derivations.

\appendix
\section{Coherent paths and reuse}

To prove the coherent part of Theorem 1 we group paths by connected components before taking norms. We then deduce the stochastic criterion (2.1) for flagged Pauli faults and show how the coherent bound propagates through consecutive windows.

\subsection{Summing fault paths}

Use the frame (3.4) for the sparse relaxation in Theorem 1. Just before the frame, resolve each path $U_B$ by orthogonal projectors $\Pi_{y,s_0}$ onto the protected report $y$ and the terminal central syndrome $s_0$. This is a decomposition for the proof. In each sector the estimate $\widehat h(y)$ and the output representative $R=R_{s_0+\sigma(\Delta(y))}$ are fixed.

To determine which sectors a path can reach, expand its local faults in Pauli terms with environment coefficients. At an input site use the Pauli basis and at a gate expand relative to the ideal Clifford on its output wires. Paulis applied to the prepared ancilla span its state space. For a fixed recorded bit $b$ the bras $\langle b_X|$ and $\langle b_X|Z$ span the readout functionals. Propagating each term to the ends of the respective rounds gives the same variables $h=(E,f)$ as in Section 2.2. Apart from phases and ancillary factors, its data operator is the net Pauli $\partial h$ applied after the ideal branch with record $y+Lh$. Thus any term nonzero on the code has $\sigma(\partial h)=s_0$ and is feasible in (3.4) by Lemma 1.

In the graph of Section 3.3 activate every location in $B$, including locations whose Pauli term is the identity. All other activity depends only on $(y,s_0)$. Consequently the components are the same for every term of this path in the sector. If the sector contribution is nonzero on the code, at least one term survives, so the size bound of Lemma 3 holds on every component and (3.5) holds on every small one. The Pauli expansion serves only to establish these support and gauge properties. For the norm estimates we sum paths as in the connected-component arguments of \cite{r15,r52}.

\medskip\noindent \textbf{Prescribing full components.} Fix mutually nonadjacent disjoint connected sets of total size $j$. Write $I_0$ for their physical locations and $J_0$ for those on their exterior vertex boundary. Let $\Pi$ sum the sector projectors that activate all nonphysical vertices inside the sets and none on the boundary. On the full input space, before applying the frame, the sum imposing these full active components is
\begin{equation*}
 \Pi\sum_{B\supseteq I_0,\,B\cap J_0=\varnothing} U_B
 =\Pi\sum_{J'\subseteq J_0}(-1)^{|J'|}
                 \sum_{B\supseteq I_0\cup J'} U_B.
\end{equation*}

For $u$ input and $v$ fresh locations in $I_0$, (2.3) bounds the norm by $2^{d_0 j}p_{\rm a}^u q_{\rm a}^v$, where $d_0\ge1$ bounds graph degree. Since $\Pi$ is an orthogonal projector, the bound is independent of the number of sectors.

\medskip\noindent \textbf{Excluding large components.} Put $z=\max(p_{\rm a},q_{\rm a})$. Only components with $u+v\ge\xi j$ can contribute on the code, by the first assertion of Lemma 3. The preceding estimate and the rooted walk count in Section 3 bound the sum over individual components larger than $L_*=\lfloor c\tau\rfloor/(b_0+2)$ by
\begin{equation*}
 S_{\rm big}=C_0 nr\sum_{j>L_*}(C_1 z^\xi)^j.
\end{equation*}

On the set of path and sector pairs $(B,(y,s_0))$, apply inclusion--exclusion to events specifying entire large components. Incompatible component prescriptions have empty intersection. For each compatible collection the preceding norm estimate is bounded by the product of the individual bounds. Hence, after encoding and applying the frame, the sum $U_{\rm bad}$ over pairs with at least one large component satisfies
\begin{equation*}
 \|U_{\rm bad}\|\le\sum_{i\ge1}\frac{S_{\rm big}^i}{i!}
 = e^{S_{\rm big}}-1\le e^{-b'\tau}
\end{equation*}
for some $b'>0$ at sufficiently small thresholds. The last inequality uses $r\le n$ and $\tau\ge\kappa\log n$ to absorb the volume factor.

\medskip\noindent \textbf{Covering prescribed sites.} Write $U_{\rm good}=U-U_{\rm bad}$. For nonempty $S$ let $P_S$ project onto framed syndrome sectors whose chosen representatives cover $S$. Every pair contributing to $P_SU_{\rm good}$ has a unique collection of small components meeting the output copies of $S$ and covering them all. Prescribe that collection and exclude large components by inclusion--exclusion at a further factor at most $e^{S_{\rm big}}\le2$. A collection of total size $j$ requires $u+v\ge\xi j$ and $v\ge\alpha|S|$, so $p_{\rm a}^u q_{\rm a}^v\le z^{\xi j/2}q_{\rm a}^{\alpha|S|/2}$. The rooted count in Section 3.3, with the boundary factors absorbed in $C_2$, gives
\begin{equation*}
 \|P_SU_{\rm good}\|\le
 2q_{\rm a}^{\alpha|S|/2}\sum_{j\ge |S|}(C_2 z^{\xi/2})^j
 \le 2q_{\rm a}^{\alpha|S|/2}
\end{equation*}
at sufficiently small thresholds.

By Lemma 3 every surviving good term after the frame is the specified $R_s$ times a gauge operator on the code. The gauge projections, phases and environment coefficients are independent of the logical state. Hence $U_{\rm good}$ has the form in (2.4) with unnormalized vectors. Writing these vectors as $\chi_s$, its norm on every unit input is $a=(\sum_s\|\chi_s\|^2)^{1/2}$, and $|1-a|\le e^{-b'\tau}$ by isometry of $U$. For large $n$ take $W=U_{\rm good}/a$. Then
\begin{equation*}
 \|U-W\|\le 2e^{-b'\tau},\qquad
 \|P_SW\|^2=\sum_{s:\,S\subseteq\operatorname{supp}R_s}\|\chi_s/a\|^2
 \le 16 q_{\rm a}^{\alpha |S|}\quad(S\ne\varnothing).
\end{equation*}

This proves (2.4) with $\phi_s=\chi_s/a$, $\gamma=\alpha$ and any $0<b_1<b'$ for sufficiently large $n$.

\subsection{From amplitudes to probabilities}

A depolarizing fault of rate $x$ on an alphabet of size $l$ dilates to an ideal branch of amplitude $\sqrt{1-x}$ and all other branches of amplitude $\sqrt{x/(l-1)}$, with orthogonal flags. The same construction covers a report flip. Its operator distance to the ideal embedding is $\sqrt{2-2\sqrt{1-x}}\le\sqrt{2x}$. Applying this at every location realizes the independent circuit at $p_{\rm a}=\sqrt{2p}$ and $q_{\rm a}=\sqrt{2q}$.

Consider any flagged classical Pauli history law satisfying (2.3). Encode one half of a maximally entangled logical state and retain the other half as a reference. After the frame, measure the central syndrome $s$, undo $R_s$, decode and perform a logical Bell measurement against the reference. Together the two outcomes identify the Pauli class modulo $\mathcal G$, since Paulis of equal syndrome differ by a logical Pauli times a gauge operator and distinct logical Paulis give orthogonal Bell states. The flags make the actual outcome law that of the framed error class. For $W$ the class of $R_s$ occurs with probability $\|\phi_s\|^2$.

The total variation distance of these laws is at most $\|U-W\|$ by the trace distance bound for pure states. Couple their common mass using auxiliary randomness conditional on the actual class and take agreement as $\mathsf{Good}$. Use the representative from $W$ on agreement. For every nonempty $S$,
\begin{equation*}
 \Pr[S\subseteq\operatorname{supp}R\mid\mathsf{Good}]
 \le \frac{(Cq_{\rm a}^\gamma)^{|S|}}{1-\|U-W\|}
 \le (2Cq_{\rm a}^\gamma)^{|S|}
\end{equation*}
for sufficiently large $n$. Taking a fixed small $p$ and then any sufficiently small $q$ proves independent recovery. The same coupling applies to the sequential flagged law of Section 7.

\subsection{Consecutive windows}

Consider $J$ successive windows on the same code with uniform sparse relaxations and confinement parameters as in Theorem 1, and the bound (2.3) in each window. Include entry faults only once. Even for a shared environment the comparison (2.4) holds after these windows with operator distance at most $J e^{-b_2\tau}$ and residual strength $C q_{\rm a}^\gamma$ for sufficiently small thresholds.

To prove this, start a new window on an exact comparison isometry $W_{\rm in}$ of strength $\rho_{\rm in}$. In each incoming syndrome sector use the support of its representative as the active input vertices. In a prescribed component union and its exterior boundary let $Q$ project onto incoming syndrome sectors realizing exactly the specified input activity there. If $u$ input sites are required active, orthogonality of the incoming sectors and (2.4) give $\|QW_{\rm in}\|\le\rho_{\rm in}^{u/2}$. The component sum before the frame becomes
\begin{equation*}
 \Pi\left(\sum_{B\supseteq I_0,\,B\cap J_0=\varnothing} U_B\right)QW_{\rm in}
\end{equation*}
with $I_0,J_0$ now restricted to fresh locations. The uniform environment bound (2.3) therefore gives the same estimate with $p_{\rm a}$ replaced by $\sqrt{\rho_{\rm in}}$. Each incoming sector contributes an ordinary Pauli to the support argument.

Tracking a Pauli frame $P$ amounts to a change of coordinates. Conjugate the window map by $P$ on the data and relabel each report of $A$ by $[P,A]$. Commuting $P$ through the ideal projectors in each Pauli term restores the branch relations, up to phases absorbed in the ancillary factors. These coordinate changes are controlled by protected records, so they form an orthogonal direct sum of isometries and preserve the norm bound on every path sum. All syndrome resolutions used here remain internal to the proof.

Choose the fresh threshold small enough that $\sqrt{C q_{\rm a}^\gamma}$ stays below the input threshold. Each actual window is isometric, so the preceding approximation error persists in norm and the next comparison adds at most $e^{-b_2\tau}$. Undo $R_s$ in each final syndrome sector, decode and discard the gauge. This channel recovers the logical input exactly on the comparison isometry. By contractivity of trace distance with a reference, the actual logical channel $\mathcal E$ satisfies $\tfrac12\|\mathcal E-\mathrm{id}\|_\diamond\le J e^{-b_2\tau}$.

\section{Estimating signs from noisy reports}

We prove Lemma 4 under the two noise models of Theorem 2, using the block variables of Section 4.3. Section B.3 gives a separate criterion for bounded windows without a signal-rank bound.

\subsection{Independent circuit faults}

\medskip\noindent \emph{Proof of Lemma 4.} Suppress the block index. Given $Y=g+Z$ with $g\in G$ and $Z$ of law $\lambda$ on $V$, estimate $\chi(g)$ by the sign of $(P_\chi\lambda)(Y)$. On an orbit of ties, choose a sign on one representative and extend by $\chi$. The resulting rule is equivariant under $G$, so the error depends only on $Z$. For uniform $g$, the signed difference of the two joint masses at $Y$ is $(P_\chi\lambda)(Y)$. Summing over $Y$ gives error $(1-\|P_\chi\lambda\|_1)/2$, the same for every true $g$.

A fixed advantage at $x_0$ implies a small error at lower noise. For $0<u<x_0$ let $m_*=\lfloor\log(1-2x_0)/\log(1-2u)\rfloor$. The parity of $m_*$ independent rate-$u$ flips has bias $(1-2u)^{m_*}\ge1-2x_0$. A further independent flip per coordinate reproduces rate $x_0$. Since the signed convolution kernel of $P_\chi$ is idempotent by the character law,
\begin{equation*}
 \epsilon\le D_\chi(x_0)\le
 \|(P_\chi\nu_u)^{*m_*}\|_1
 \le D_\chi(u)^{m_*},\qquad
 1-D_\chi(u)\le\frac{\log(1/\epsilon)}{m_*}=O(u).
\tag{B.1}
\end{equation*}

For a binary parity, combining two independent flips of probability $u$ gives error probability $2u(1-u)$ \cite[Eq. (8)]{r53}, so their biases multiply. Equation (B.1) extends this argument to character projections on a quotient. To apply it to circuit noise, we account for the correlations between reports affected by the same gate.

\medskip\noindent \textbf{Reduction to independent flips.} We show that convolving the law of $N$ with a suitable probability law yields independent flips of common rate $u=O(q^{1/B})$.

On the $l\le B$ reports affected by one source let $\pi$ be its displacement law. With $\delta_0$ the point mass at zero, $\|\delta_0-\pi\|_1\le2q$. Its convolution inverse $\pi^{-1}=\sum_{j\ge0}(\delta_0-\pi)^{*j}$ has mass one and $\|\pi^{-1}-\delta_0\|_1\le2q/(1-2q)$. Let $Q$ be independent flips of rate $v=(4q)^{1/B}<1/2$ on these reports. Each atom has mass at least $v^B=4q$, whereas $\pi^{-1}\ast Q$ differs pointwise from $Q$ by at most $2q/(1-2q)$. Thus $\pi^{-1}\ast Q$ is a probability law whose convolution with $\pi$ gives $Q$. Apply this construction independently to all sources and pad each report to $B$ contributions with independent rate-$v$ flips. The resulting rate is $u=(1-(1-2v)^B)/2\le Bv$.

Use the deterministic estimator for the actual marginal law $\lambda_b$ of $[N_b]$. Projection to $V_b$ and contraction under convolution give $\|P_\chi\lambda_b\|_1\ge D_{b\chi}(u)$. By (B.1) each retained sign has error $O(u)$. At $q=0$ the same rule recovers every retained sign exactly.

Each sign error depends only on the fresh sources affecting its block. The event that a given site of $F$ is nonzero has probability at most $Bq$ and also depends only on its sources. Across all passes each source enters at most $k_*=B(2^K+1)$ of these events. For any selection of events $C_i$, Finner's inequality \cite{r54} gives
\begin{equation*}
 \Pr\Big[\bigcap_i C_i\Big]\le\prod_i \Pr[C_i]^{1/k_*}.
\end{equation*}

Indeed, integrate one independent source at a time, applying H\"{o}lder with exponent $k_*$ to the functions involving that source and padding with ones. Iteration gives the product of the individual $k_*$-norms. The input faults remain independent of these events. We obtain (4.4) with $\gamma=1/(Bk_*)$, increasing $C$ if necessary.

\subsection{Correlated local stochastic faults}

Assign each of $j$ prescribed nonzero coordinates of $(N,F)$ across the window to a source. There are at most $B^j$ assignments and each requires at least $j/B$ faults. Together with any prescribed input faults, this gives the joint LS bound at strengths $p,x$ with $x=Bq^{1/B}$. Take $2\sqrt x\le t$.

Fix a block and suppress its index. A shift $g\in G\setminus U(t)$ cannot be simulated. We use the duality between fractional covers and spread measures \cite{r55} on the family of flip sets producing $g$. Maximize $\sum_{[Z]=g}a_Z$ over $a_Z\ge0$ subject to $\sum_{Z\supseteq I}a_Z\le t^{|I|}$ for every $I$, including the empty set. The finite optimum is strictly below one, since a feasible unit mass would simulate $g$. Linear programming duality gives weights $c_I^g\ge0$ satisfying
\begin{equation*}
 \sum_{I\subseteq Z}c_I^g\ge1\quad([Z]=g),\qquad
 \sum_I c_I^g t^{|I|}<1,\qquad c_\varnothing^g=0.
\tag{B.2}
\end{equation*}

To impose the last equality, remove the empty-set term and divide the remaining weights by $1-c_\varnothing^g>0$. Score a candidate flip set $N'$ by
\begin{equation*}
 S_b(N')=\sum_{g\in G\setminus U(t)}\sum_{I\ne\varnothing}
 c_I^g\,\mathbf1\{2|I\cap N'|\ge |I|\}.
\end{equation*}

Among decompositions $Y_b=[N']+g'$ with $g'\in G$, minimize $S_b(N')$ with fixed tie breaking and return the class of $g'$ modulo $U(t)$. A wrong class implies $[N_b+N']\in G\setminus U(t)$. Every subset of the symmetric difference has at least half its sites in one of $N_b,N'$. Applying (B.2) to that difference yields $S_b(N_b)+S_b(N')\ge1$, hence $2S_b(N_b)\ge1$ by minimality.

For $j$ prescribed blocks across the window, the probability that all classes are wrong is bounded by
\begin{equation*}
 \mathbb E\prod_b 2S_b(N_b)
 \le \left(2^{K+1}\frac{2\sqrt x}{t}\right)^j.
\tag{B.3}
\end{equation*}

To see (B.3), expand the product using one nonempty subset $I$ per block. These subsets are disjoint, so summing over witnesses for half occupancy bounds the joint probability by $\prod_I(2\sqrt x)^{|I|}$. For each shift, summing with weights $c_I^g$ costs at most $2\sqrt x/t$ by (B.2) and $|I|\ge1$. There are at most $2^K$ shifts per block. Requiring additional faults at $i$ input sites and $l$ specified sites of the fresh Pauli layers gives a further factor $p^i x^l$. Finally, $k$ prescribed erroneous character bits require at least $k/K$ wrong classes. Since $x=Bq^{1/B}$, the joint bound (4.4) follows with $\gamma=1/(2BK)$ and a sufficiently large $C$. $\square$

\subsection{When short parities suffice without a rank bound}

For a bounded window we can replace the signal-rank assumption in Theorem 2 by a growth bound on parities. Among the inclusion-minimal nonempty deterministic parities of the window, retain those with $A_u\ne I$. Let $N_j$ bound the number of retained length-$j$ parities through any report. Suppose $N_j\le C_\epsilon e^{\epsilon j}$ uniformly for every $\epsilon>0$. Then all three recovery conditions are equivalent to $\mathsf{Lin}(J_{\le m})$ for some constant $m$, where $J_{\le m}$ counts the retained parities of length at most $m$ that change sign.

\medskip\noindent \emph{Proof.} For sufficiency impose $u\cdot Lh=0$ for these short parities and the full terminal condition. The equations are sparse because the window length and $\sum_{j\le m}N_j$ are bounded. Replacing $h$ by the input $\partial h$ alone changes the reports only through the removed fresh faults. Every parity responding to the terminal syndrome must see such a change, and each fresh variable affects boundedly many short parities. Thus $J_{\le m}(s)\le C|f|$, and Theorem 1 applies.

For necessity use random retention as in information percolation \cite{r56}. Keep each report with probability $t=1-2q$ and otherwise replace it with a fair bit. Revealing the retained set can only decrease the affinity in (3.2). The two projected ideal cosets coincide unless a responding parity survives, since a separating functional on the retained coordinates extends by zero. Decomposing its support shows that some minimal responding parity must then survive.

Each short responding parity loses a bit with probability at least $2q$. For each single-site factor of $R_s$ the chance that any longer parity responding to that factor survives is at most $\theta_m=D\sum_{j>m}N_jt^j$, which tends to zero for fixed $q$. Here $D$ bounds participation over the window. The events that these parities fail to survive are decreasing in the independent retention bits, hence positively associated by induction conditioning on one bit. Consequently
\begin{equation*}
 e^{-W(s)}\ge(2q)^{J_{\le m}(s)}(1-\theta_m)^{\mu(s)}.
\end{equation*}

Choose $m$ so that $-\log(1-\theta_m)$ is less than half the linear coefficient for $W$ from (3.2). This gives $\mathsf{Lin}(J_{\le m})$. $\square$

\section{Upper bound for tree readout}

We prove the first line of (7.1) and its recovery consequence, using the path products $Y_v$, biases $t_v$ and statistic $Z$ of Section 7.1.

\subsection{Shared sources under independent noise}

Two paths can share gate faults even after they diverge. Write $J(v,v')$ for the number of sources that can affect reports on both paths. In the normalized second moment, all unshared source factors cancel. Each shared factor has absolute value at most $(1-2q)^{-2}\le e^{8q}$. Hence $\mathbb E[aZ]=1$ and, for independent uniform paths $v,v'$,
\begin{equation*}
 \operatorname{Var}(aZ)\le\mathbb E_{v,v'}[e^{8qJ(v,v')}-1].
\end{equation*}

Let $w_i^{>k}$ be the fraction of paths on which source $i$ can affect a report at depth greater than $k$. At most $2Bk$ shared sources touch the first $k$ edges of either path. Any other shared source touches deeper edges of both. A union bound followed by Cauchy--Schwarz gives
\begin{equation*}
 \Pr[J>2Bk]\le \sum_i(w_i^{>k})^2
 \le B^2\sum_{j=k+1}^{2h+1}3^{-\min(j,h)}
 \le C_B\,3^{-k/2}.
\end{equation*}

At depth $j$ the $3^{\min(j,h)}$ edges have equal path fractions. Each source touches at most $B$ edges and each edge at most $B$ sources, yielding the middle inequality. Within the depth sum, the private chains and terminal edges contribute $(h+1)3^{-h}$ for $k<h$ and $(2h+1-k)_+3^{-h}$ for $k\ge h$, which gives the last bound. Thus $J$ has a uniform exponential moment and $\mathbb E[J e^{8qJ}]=O(1)$ for small $q$. It follows that $\operatorname{Var}(aZ)=O(q)$.

\subsection{Matching a finite set of marginals}

To transfer this estimate to partially specified noise laws, we bound each path parity from below by a low-degree polynomial. Put
\begin{equation*}
 Q(N)=\sum_{j<u}(-2)^j\binom Nj-2^u\binom Nu,\qquad
 G(N)=(-1)^N-Q(N).
\end{equation*}

Taylor's theorem for $z^N$ about $1$ at $z=-1$ bounds the absolute remainder after degree $u-1$ by $2^u\binom Nu$, so $0\le G(N)\le 2^{u+1}\binom Nu$. Under independent noise, even fixing any one source to any label, $\binom Nu\le 4^{-u}5^N$ gives, for $N=N_v$,
\begin{equation*}
 \mathbb E G(N)^2\le 4^{1-u}\mathbb E 25^N
 \le 100\cdot4^{-u}e^{24BLq}\le t_v^2/16.
\end{equation*}

Here the fixed source contributes at most $25$ to the exponential moment. The last step uses $100\cdot 4^{-6}<1/16$, $32\log 4-24>8$ and the lower bound on $t_v$ in Section 7.1.

Write $\overline G=3^{-h}\sum_v G(N_v)/t_v$, and let $\overline G^{(i)}$ denote its value after independently resampling source $i$. For any fixed old and new labels, the $L^2$ norm of the difference over the remaining sources is at most $w_i^{>0}/2$ by the preceding bound and the triangle inequality. The labels differ with probability at most $2q$. The Efron--Stein inequality for independent replacements \cite{r57,r58} gives
\begin{equation*}
 \operatorname{Var}(\overline G)\le\tfrac12\sum_i
 \mathbb E(\overline G-\overline G^{(i)})^2
 \le \tfrac q4\sum_i(w_i^{>0})^2=O(q).
\end{equation*}

For the first inequality reveal sources in order. Each conditional-mean increment has squared norm equal to half the mean squared difference between the conditional means for two independent labels given the past. Jensen's inequality bounds this by the corresponding replacement term.

Under independence the normalized average of $Q(N_v)$ equals $aZ-\overline G$, with mean at least $3/4$ and variance $O(q)$. Conditional on all faults outside the tree readouts, $N_v$ is a constant plus the sum of the $L$ readout flips on $v$. Thus the polynomial average has multilinear degree at most $\min(u,L)$ in the tree flips. Its first two moments are unchanged under the first hypothesis of (7.1). Since the average is pointwise at most $aZ$, Chebyshev's inequality gives $\Pr[aZ\le0]\le Cq$. The estimator itself uses only $Z$.

Counting $aZ\le0$ as a possible error gives a virtual measurement of each replaced check. Treat each tree flip vector as one independent source and keep individual gate faults as separate sources. Each source influences boundedly many sign-error events and final data sites, including for the direct readings. Each event has probability $O(q)$ and depends only on fresh sources. Finner's bound in Appendix B.1 therefore gives joint LS control. Section 4.4 with the full list $H$ and $r=1$ proves physical recovery. $\square$


\begingroup\small\begin{thebibliography}{99}

\bibitem{r1} Stahl C 2024 Single-shot quantum error correction in intertwined toric codes \emph{Phys. Rev. B} \textbf{110} 075143
\href{https://doi.org/10.1103/PhysRevB.110.075143}{\nolinkurl{doi:10.1103/PhysRevB.110.075143}}

\bibitem{r2} Dennis E, Kitaev A, Landahl A and Preskill J 2002 Topological quantum memory \emph{J. Math. Phys.} \textbf{43} 4452--4505
\href{https://doi.org/10.1063/1.1499754}{\nolinkurl{doi:10.1063/1.1499754}}

\bibitem{r3} Terhal B M 2015 Quantum error correction for quantum memories \emph{Rev. Mod. Phys.} \textbf{87} 307--346
\href{https://doi.org/10.1103/RevModPhys.87.307}{\nolinkurl{doi:10.1103/RevModPhys.87.307}}

\bibitem{r4} Fawzi O, Grospellier A and Leverrier A 2018 Constant overhead quantum fault-tolerance with quantum expander codes \emph{2018 IEEE 59th Annual Symp. on Foundations of Computer Science (FOCS)} pp 743--754
\href{https://doi.org/10.1109/FOCS.2018.00076}{\nolinkurl{doi:10.1109/FOCS.2018.00076}}

\bibitem{r5} Leverrier A, Tillich J-P and Z\'{e}mor G 2015 Quantum expander codes \emph{2015 IEEE 56th Annual Symp. on Foundations of Computer Science (FOCS)} pp 810--824
\href{https://doi.org/10.1109/FOCS.2015.55}{\nolinkurl{doi:10.1109/FOCS.2015.55}}

\bibitem{r6} Bomb\'{\i}n H 2015 Single-shot fault-tolerant quantum error correction \emph{Phys. Rev. X} \textbf{5} 031043
\href{https://doi.org/10.1103/PhysRevX.5.031043}{\nolinkurl{doi:10.1103/PhysRevX.5.031043}}

\bibitem{r7} Bomb\'{\i}n H 2015 Gauge color codes: optimal transversal gates and gauge fixing in topological stabilizer codes \emph{New J. Phys.} \textbf{17} 083002
\href{https://doi.org/10.1088/1367-2630/17/8/083002}{\nolinkurl{doi:10.1088/1367-2630/17/8/083002}}

\bibitem{r8} Brown B J, Nickerson N H and Browne D E 2016 Fault-tolerant error correction with the gauge color code \emph{Nat. Commun.} \textbf{7} 12302
\href{https://doi.org/10.1038/ncomms12302}{\nolinkurl{doi:10.1038/ncomms12302}}

\bibitem{r9} Kubica A and Vasmer M 2022 Single-shot quantum error correction with the three-dimensional subsystem toric code \emph{Nat. Commun.} \textbf{13} 6272
\href{https://doi.org/10.1038/s41467-022-33923-4}{\nolinkurl{doi:10.1038/s41467-022-33923-4}}

\bibitem{r10} Campbell E T 2019 A theory of single-shot error correction for adversarial noise \emph{Quantum Sci. Technol.} \textbf{4} 025006
\href{https://doi.org/10.1088/2058-9565/aafc8f}{\nolinkurl{doi:10.1088/2058-9565/aafc8f}}

\bibitem{r11} Quintavalle A O, Vasmer M, Roffe J and Campbell E T 2021 Single-shot error correction of three-dimensional homological product codes \emph{PRX Quantum} \textbf{2} 020340
\href{https://doi.org/10.1103/PRXQuantum.2.020340}{\nolinkurl{doi:10.1103/PRXQuantum.2.020340}}

\bibitem{r12} Calderbank A R and Shor P W 1996 Good quantum error-correcting codes exist \emph{Phys. Rev. A} \textbf{54} 1098--1105
\href{https://doi.org/10.1103/PhysRevA.54.1098}{\nolinkurl{doi:10.1103/PhysRevA.54.1098}}

\bibitem{r13} Steane A M 1996 Multiple-particle interference and quantum error correction \emph{Proc. R. Soc. A} \textbf{452} 2551--2577
\href{https://doi.org/10.1098/rspa.1996.0136}{\nolinkurl{doi:10.1098/rspa.1996.0136}}

\bibitem{r14} Midha S, Gopalakrishnan S and Abanin D A 2026 Universal local decoders for confined quantum LDPC codes
\href{https://arxiv.org/abs/2612.17305v1}{\nolinkurl{arXiv:2612.17305v1}}

\bibitem{r15} Zhao Y, Han Z and Liu Z-W 2026 Fault-tolerant single-shot quantum error correction under general local circuit noise
\href{https://arxiv.org/abs/2612.22323v1}{\nolinkurl{arXiv:2612.22323v1}}

\bibitem{r16} Higgott O and Breuckmann N P 2021 Subsystem codes with high thresholds by gauge fixing and reduced qubit overhead \emph{Phys. Rev. X} \textbf{11} 031039
\href{https://doi.org/10.1103/PhysRevX.11.031039}{\nolinkurl{doi:10.1103/PhysRevX.11.031039}}

\bibitem{r17} Hastings M B and Haah J 2021 Dynamically generated logical qubits \emph{Quantum} \textbf{5} 564
\href{https://doi.org/10.22331/q-2021-10-19-564}{\nolinkurl{doi:10.22331/q-2021-10-19-564}}

\bibitem{r18} Poulin D 2005 Stabilizer formalism for operator quantum error correction \emph{Phys. Rev. Lett.} \textbf{95} 230504
\href{https://doi.org/10.1103/PhysRevLett.95.230504}{\nolinkurl{doi:10.1103/PhysRevLett.95.230504}}

\bibitem{r19} Bacon D 2006 Operator quantum error-correcting subsystems for self-correcting quantum memories \emph{Phys. Rev. A} \textbf{73} 012340
\href{https://doi.org/10.1103/PhysRevA.73.012340}{\nolinkurl{doi:10.1103/PhysRevA.73.012340}}

\bibitem{r20} Aliferis P, Gottesman D and Preskill J 2006 Quantum accuracy threshold for concatenated distance-3 code \emph{Quantum Inf. Comput.} \textbf{6} 97--165
\href{https://doi.org/10.26421/QIC6.2-1}{\nolinkurl{doi:10.26421/QIC6.2-1}}

\bibitem{r21} Terhal B M and Burkard G 2005 Fault-tolerant quantum computation for local non-Markovian noise \emph{Phys. Rev. A} \textbf{71} 012336
\href{https://doi.org/10.1103/PhysRevA.71.012336}{\nolinkurl{doi:10.1103/PhysRevA.71.012336}}

\bibitem{r22} Aharonov D, Kitaev A and Preskill J 2006 Fault-tolerant quantum computation with long-range correlated noise \emph{Phys. Rev. Lett.} \textbf{96} 050504
\href{https://doi.org/10.1103/PhysRevLett.96.050504}{\nolinkurl{doi:10.1103/PhysRevLett.96.050504}}

\bibitem{r23} Bacon D, Flammia S T, Harrow A W and Shi J 2017 Sparse quantum codes from quantum circuits \emph{IEEE Trans. Inf. Theory} \textbf{63} 2464--2479
\href{https://doi.org/10.1109/TIT.2017.2663199}{\nolinkurl{doi:10.1109/TIT.2017.2663199}}

\bibitem{r24} Delfosse N and Paetznick A 2023 Spacetime codes of Clifford circuits
\href{https://arxiv.org/abs/2304.05943v2}{\nolinkurl{arXiv:2304.05943v2}}

\bibitem{r25} Aaronson S and Gottesman D 2004 Improved simulation of stabilizer circuits \emph{Phys. Rev. A} \textbf{70} 052328
\href{https://doi.org/10.1103/PhysRevA.70.052328}{\nolinkurl{doi:10.1103/PhysRevA.70.052328}}

\bibitem{r26} Gidney C 2021 Stim: a fast stabilizer circuit simulator \emph{Quantum} \textbf{5} 497
\href{https://doi.org/10.22331/q-2021-07-06-497}{\nolinkurl{doi:10.22331/q-2021-07-06-497}}

\bibitem{r27} Kovalev A A and Pryadko L P 2013 Fault tolerance of quantum low-density parity check codes with sublinear distance scaling \emph{Phys. Rev. A} \textbf{87} 020304
\href{https://doi.org/10.1103/PhysRevA.87.020304}{\nolinkurl{doi:10.1103/PhysRevA.87.020304}}

\bibitem{r28} Fawzi O, Grospellier A and Leverrier A 2018 Efficient decoding of random errors for quantum expander codes \emph{Proc. 50th Annual ACM SIGACT Symp. on Theory of Computing (STOC)} pp 521--534
\href{https://doi.org/10.1145/3188745.3188886}{\nolinkurl{doi:10.1145/3188745.3188886}}

\bibitem{r29} Fuchs C A and van de Graaf J 1999 Cryptographic distinguishability measures for quantum-mechanical states \emph{IEEE Trans. Inf. Theory} \textbf{45} 1216--1227
\href{https://doi.org/10.1109/18.761271}{\nolinkurl{doi:10.1109/18.761271}}

\bibitem{r30} Fujiwara Y 2014 Ability of stabilizer quantum error correction to protect itself from its own imperfection \emph{Phys. Rev. A} \textbf{90} 062304
\href{https://doi.org/10.1103/PhysRevA.90.062304}{\nolinkurl{doi:10.1103/PhysRevA.90.062304}}

\bibitem{r31} Ashikhmin A, Lai C-Y and Brun T A 2020 Quantum data--syndrome codes \emph{IEEE J. Sel. Areas Commun.} \textbf{38} 449--462
\href{https://doi.org/10.1109/JSAC.2020.2968997}{\nolinkurl{doi:10.1109/JSAC.2020.2968997}}

\bibitem{r32} Delfosse N, Reichardt B W and Svore K M 2022 Beyond single-shot fault-tolerant quantum error correction \emph{IEEE Trans. Inf. Theory} \textbf{68} 287--301
\href{https://doi.org/10.1109/TIT.2021.3120685}{\nolinkurl{doi:10.1109/TIT.2021.3120685}}

\bibitem{r33} Kitaev A Yu 2003 Fault-tolerant quantum computation by anyons \emph{Ann. Phys.} \textbf{303} 2--30
\href{https://doi.org/10.1016/S0003-4916(02)00018-0}{\nolinkurl{doi:10.1016/S0003-4916(02)00018-0}}

\bibitem{r34} Fowler A G, Mariantoni M, Martinis J M and Cleland A N 2012 Surface codes: towards practical large-scale quantum computation \emph{Phys. Rev. A} \textbf{86} 032324
\href{https://doi.org/10.1103/PhysRevA.86.032324}{\nolinkurl{doi:10.1103/PhysRevA.86.032324}}

\bibitem{r35} Bravyi S, Poulin D and Terhal B 2010 Tradeoffs for reliable quantum information storage in 2D systems \emph{Phys. Rev. Lett.} \textbf{104} 050503
\href{https://doi.org/10.1103/PhysRevLett.104.050503}{\nolinkurl{doi:10.1103/PhysRevLett.104.050503}}

\bibitem{r36} Bravyi S and Terhal B 2009 A no-go theorem for a two-dimensional self-correcting quantum memory based on stabilizer codes \emph{New J. Phys.} \textbf{11} 043029
\href{https://doi.org/10.1088/1367-2630/11/4/043029}{\nolinkurl{doi:10.1088/1367-2630/11/4/043029}}

\bibitem{r37} Lin Y, Huang S and Brown K R 2024 Single-shot error correction on toric codes with high-weight stabilizers \emph{Phys. Rev. A} \textbf{109} 052438
\href{https://doi.org/10.1103/PhysRevA.109.052438}{\nolinkurl{doi:10.1103/PhysRevA.109.052438}}

\bibitem{r38} Lin Y, Anand A and Brown K R 2025 Dynamic local single-shot checks for toric codes
\href{https://arxiv.org/abs/2511.20576v1}{\nolinkurl{arXiv:2511.20576v1}}

\bibitem{r39} Duivenvoorden K, Breuckmann N P and Terhal B M 2019 Renormalization group decoder for a four-dimensional toric code \emph{IEEE Trans. Inf. Theory} \textbf{65} 2545--2562
\href{https://doi.org/10.1109/TIT.2018.2879937}{\nolinkurl{doi:10.1109/TIT.2018.2879937}}

\bibitem{r40} Higgott O and Breuckmann N P 2023 Improved single-shot decoding of higher-dimensional hypergraph-product codes \emph{PRX Quantum} \textbf{4} 020332
\href{https://doi.org/10.1103/PRXQuantum.4.020332}{\nolinkurl{doi:10.1103/PRXQuantum.4.020332}}

\bibitem{r41} Bravyi S, Duclos-Cianci G, Poulin D and Suchara M 2013 Subsystem surface codes with three-qubit check operators \emph{Quantum Inf. Comput.} \textbf{13} 963--985
\href{https://doi.org/10.26421/QIC13.11-12-4}{\nolinkurl{doi:10.26421/QIC13.11-12-4}}

\bibitem{r42} Panteleev P and Kalachev G 2022 Asymptotically good quantum and locally testable classical LDPC codes \emph{Proc. 54th Annual ACM SIGACT Symp. on Theory of Computing (STOC)} pp 375--388
\href{https://doi.org/10.1145/3519935.3520017}{\nolinkurl{doi:10.1145/3519935.3520017}}

\bibitem{r43} Leverrier A and Z\'{e}mor G 2022 Quantum Tanner codes \emph{2022 IEEE 63rd Annual Symp. on Foundations of Computer Science (FOCS)} pp 872--883
\href{https://doi.org/10.1109/FOCS54457.2022.00117}{\nolinkurl{doi:10.1109/FOCS54457.2022.00117}}

\bibitem{r44} Leverrier A and Z\'{e}mor G 2023 Decoding quantum Tanner codes \emph{IEEE Trans. Inf. Theory} \textbf{69} 5100--5115
\href{https://doi.org/10.1109/TIT.2023.3267945}{\nolinkurl{doi:10.1109/TIT.2023.3267945}}

\bibitem{r45} Gu S, Tang E, Caha L, Choe S H, He Z and Kubica A 2024 Single-shot decoding of good quantum LDPC codes \emph{Commun. Math. Phys.} \textbf{405} 85
\href{https://doi.org/10.1007/s00220-024-04951-6}{\nolinkurl{doi:10.1007/s00220-024-04951-6}}

\bibitem{r46} Bharti K, Haug T, Khu D and Tanggara A 2026 Single-shot error correction at optimal spacetime cost
\href{https://arxiv.org/abs/2610.03684v1}{\nolinkurl{arXiv:2610.03684v1}}

\bibitem{r47} Evans W, Kenyon C, Peres Y and Schulman L J 2000 Broadcasting on trees and the Ising model \emph{Ann. Appl. Probab.} \textbf{10} 410--433
\href{https://doi.org/10.1214/aoap/1019487349}{\nolinkurl{doi:10.1214/aoap/1019487349}}

\bibitem{r48} Delfosse N, Beverland M E and Tremblay M A 2021 Bounds on stabilizer measurement circuits and obstructions to local implementations of quantum LDPC codes
\href{https://arxiv.org/abs/2109.14599v1}{\nolinkurl{arXiv:2109.14599v1}}

\bibitem{r49} Bravyi S, Cross A W, Gambetta J M, Maslov D, Rall P and Yoder T J 2024 High-threshold and low-overhead fault-tolerant quantum memory \emph{Nature} \textbf{627} 778--782
\href{https://doi.org/10.1038/s41586-024-07107-7}{\nolinkurl{doi:10.1038/s41586-024-07107-7}}

\bibitem{r50} DiVincenzo D P and Aliferis P 2007 Effective fault-tolerant quantum computation with slow measurements \emph{Phys. Rev. Lett.} \textbf{98} 020501
\href{https://doi.org/10.1103/PhysRevLett.98.020501}{\nolinkurl{doi:10.1103/PhysRevLett.98.020501}}

\bibitem{r51} Google Quantum AI and Collaborators 2025 Quantum error correction below the surface code threshold \emph{Nature} \textbf{638} 920--926
\href{https://doi.org/10.1038/s41586-024-08449-y}{\nolinkurl{doi:10.1038/s41586-024-08449-y}}

\bibitem{r52} Han Z, Zhao Y, Xu Y, Wang Y and Liu Z-W 2026 Coherent error threshold for quantum LDPC codes
\href{https://arxiv.org/abs/2609.20537v1}{\nolinkurl{arXiv:2609.20537v1}}

\bibitem{r53} Wu W, Fan B and Siegel P H 2017 Generalized partial orders for polar code bit-channels \emph{55th Annual Allerton Conf. on Communication, Control, and Computing} pp 541--548
\href{https://doi.org/10.1109/ALLERTON.2017.8262784}{\nolinkurl{doi:10.1109/ALLERTON.2017.8262784}}

\bibitem{r54} Finner H 1992 A generalization of H\"{o}lder's inequality and some probability inequalities \emph{Ann. Probab.} \textbf{20} 1893--1901
\href{https://doi.org/10.1214/aop/1176989534}{\nolinkurl{doi:10.1214/aop/1176989534}}

\bibitem{r55} Frankston K, Kahn J, Narayanan B and Park J 2021 Thresholds versus fractional expectation-thresholds \emph{Ann. Math.} \textbf{194} 475--495
\href{https://doi.org/10.4007/annals.2021.194.2.2}{\nolinkurl{doi:10.4007/annals.2021.194.2.2}}

\bibitem{r56} Polyanskiy Y and Wu Y 2019 Application of the information-percolation method to reconstruction problems on graphs \emph{Math. Stat. Learn.} \textbf{2} 1--24
\href{https://doi.org/10.4171/MSL/10}{\nolinkurl{doi:10.4171/MSL/10}}

\bibitem{r57} Efron B and Stein C 1981 The jackknife estimate of variance \emph{Ann. Stat.} \textbf{9} 586--596
\href{https://doi.org/10.1214/aos/1176345462}{\nolinkurl{doi:10.1214/aos/1176345462}}

\bibitem{r58} Steele J M 1986 An Efron--Stein inequality for nonsymmetric statistics \emph{Ann. Stat.} \textbf{14} 753--758
\href{https://doi.org/10.1214/aos/1176349952}{\nolinkurl{doi:10.1214/aos/1176349952}}

\end{thebibliography}\endgroup
\end{document}